# Imperfections by Design: The DMX Database of Defect Physics & Chemistry in Monolayer 2D Materials

Addis Fuhr,[1] Panchapakesan Ganesh,[1] Paul R. C. Kent,[2] Massimiliano Lupo Pasini,[2] Bobby G. Sumpter[1]

[1]Center for Nanophase Materials Sciences, Oak Ridge National Laboratory, Oak Ridge, Tennessee 37831, United States
[2]Computational Sciences and Engineering Division, Oak Ridge National Laboratory, Oak Ridge, Tennessee 37831, United States
*Correspondence: fuhras@ornl.gov

## Abstract

Atomic defects in two-dimensional materials can create new functionality or degrade performance in conventional applications. These changes depend on the host chemistry, local coordination, and defect configuration, an interplay that only a dataset spanning these variables systematically can capture. We therefore present the Defects in $MX_2$ (DMX) database, comprising roughly 600 defective configurations derived from approximately 60 semiconducting, metallic, and half-metallic monolayer hosts. In addition to intrinsic defects (vacancies, antisites, interstitials), it includes extrinsic defects (adatoms, dopants), which existing defect databases largely omit. DMX combines semilocal density-functional theory (DFT) for structure, energetics, and chemical bonding; hybrid-functional spin-resolved electronic structure; and spin-orbit coupled DFT for magnetic anisotropy. DMX yields chemical-potential-dependent defect stability, defect-induced changes in electronic character and magnetic anisotropy, and distinct charge-redistribution responses describing chemical bonding. Many trends follow from physical and chemical intuition. Yet, broad distributions within each defect class reveal strong dependence on host chemistry and phase. DMX therefore maps where intuition holds and where it does not, providing both mechanistic insight and a quantitative testbed for predictive models.

## Introduction

Monolayer $MX_2$ phases – where M is a transition metal and X is a chalcogen or oxygen – are among the most versatile material platforms for clean energy, microelectronics, and quantum information technologies.[1,2] Their ground states span insulators, semiconductors, metals, and half-metals with widely varying electron correlation and spin polarization – a diversity rare within a single structural family that underpins spintronic, valleytronic, superconducting, photodetector, and transistor technologies.[3-11] Atomic defects complicate this promise, reshaping electronic, optical, and quantum properties in idiosyncratic ways.[12] For example, the same defect type (e.g., an anion vacancy) can create single-photon emission in $WSe_2$,[13] enable multistate memory in $ReS_2$,[14] or induce room-temperature ferromagnetism in $VSe_2$.[15] Alternatively, defects can just as easily enhance or suppress superconductivity in $NbSe_2$ depending on their concentration,[16] or degrade carrier mobility in $MoS_2$ transistors.[17]

Anticipating these structure-property relationships, rather than discovering them after the fact, matters for two reasons.[18,19] First, most defects form unintentionally during growth, processing, or device operation. Hence, distinguishing a defect's experimental fingerprint from the intrinsic signal of the host (e.g., in a STEM or STM image,[20,21] a photoluminescence spectrum,[22] or a magnetization measurement[23]) requires prior knowledge of which signatures to expect. Second, improved performance for artificial intelligence and machine learning (AI/ML)-driven experimental pipelines require recognizing defects in real time rather than through post-hoc analysis.[21,24-32] Such predictive knowledge could ultimately turn defects from a liability into a tool for tailoring material properties via controlled synthesis or device fabrication protocols.

Predictive models of defect response – physics-based or data-driven – require a foundation of structure-property relationships across three domains: defect stability (e.g., determining which chemical conditions favor distinct defect chemistries), electronic and magnetic structure (e.g., whether a defect introduces gap states in a semiconductor, shifts the Fermi-level DOS of a metal, or removes a half-metal's fully spin-polarized channel), and chemical bonding (e.g., how atom-resolved charge transfer connects local charge redistribution to distinct defect-induced electronic, optical, quantum, or magnetic responses). [12,33-36]

High-throughput defect databases have begun to supply such descriptions, but within narrower domains. The Quantum Point Defect (QPOD) database catalogs intrinsic vacancies and antisites across 82 2D semiconductors and insulators at the semilocal level,[37] while the 2D Material Defect (2DMD) datasets densely sample defect configurations within a handful of hosts such as $MoS_2$, $WSe_2$, and hBN.[38] Predicting defect response across $MX_2$ phases, however, requires capturing localized d states: where they sit relative to the host band edges, and how strongly exchange splits them into spin-polarized levels. Semilocal functionals such as Perdew-Burke-Ernzerhof (PBE) are reasonably reliable for formation energies but underestimate band gaps and misrepresent the exchange splitting that governs magnetic moments[39] – precisely the quantities needed to predict whether a defect introduces relevant electronic levels, though not whether those levels are optically active.[13,40] In addition, no existing defect database combines extrinsic adatoms and dopants, metallic and half-metallic hosts, hybrid-functional electronic structure, spin-orbit coupling, and systematic descriptors of chemical bonding.

We therefore present the Defects in $MX_2$ (DMX) database, spanning vacancies, antisites, interstitials, adatoms, and substitutional dopants in semiconducting, metallic, and half-metallic monolayers. The resulting distributions reveal both recurring trends and substantial host-dependent variation. Dopant formation energies rise with d-electron count within a given host, defect-induced moments in nonmagnetic semiconductors cluster near integer values consistent with spin-only filling of the introduced valence electrons, adatom charge donation weakens with d-shell filling, and defects tend to reduce magnetic anisotropy in strongly anisotropic Cr- and Mn-based hosts while inducing it in some nonmagnetic hosts with strong spin-orbit coupling. On the other hand, 5d hosts show no larger orbital-to-spin moment ratio than 3d hosts, changes in the Fermi-level DOS do not predict moment formation in nonmagnetic metals, and neither bond angle nor p-d hybridization alone predicts a host's charge response. By resolving which of these trends survive across host chemistries and which break down, DMX offers both mechanistic insight and a quantitative benchmark for multivariate predictive models.

## Results and Discussion

### *Dataset Overview and Computational Workflow*

DMX is built from ~60 defect-free parent $MX_2$ monolayers drawn from the Computational 2D Materials Database (C2DB),[41,42] with 1H (trigonal-prismatic) and 1T (octahedral) polymorphs in near-equal proportion (Table S1). Six main defect classes are introduced systematically into each parent (Figure 1, shown for $VSe_2$): metal and anion antisites ($A_M$, $A_A$), transition-metal adatoms and dopants ($TM_A$, $TM_D$), and metal and anion vacancies ($V_M$, $V_A$). While these are the dominant defect classes of the dataset, to a lesser extent metal and anion interstitials, alkali dopants and adatoms, and other defects are included to span a larger configurational space that, while less commonly observed, have been experimentally realized (see Figure S1 for full statistical distribution). Together, this results in DMX having over 600 defective configurations. The workflow proceeds in two stages (Figure 1). Each defect structure is first relaxed with PBE, whose total energies and Bader charges provide formation energies and atom-resolved charge transfer (see Methods). In the second stage, the electronic structure calculations are performed at the HSE06 level to determine the DOS and magnetic moments. PBE commonly underestimates semiconductor band gaps, which is dramatically improved with HSE06; though, benchmark averages from other material sets do not establish its exact error for DMX.[39] Lastly, the PBE electronic structures are calculated with spin-orbit coupling (PBE+SOC) to determine magneto-crystalline anisotropy and orbital moments.

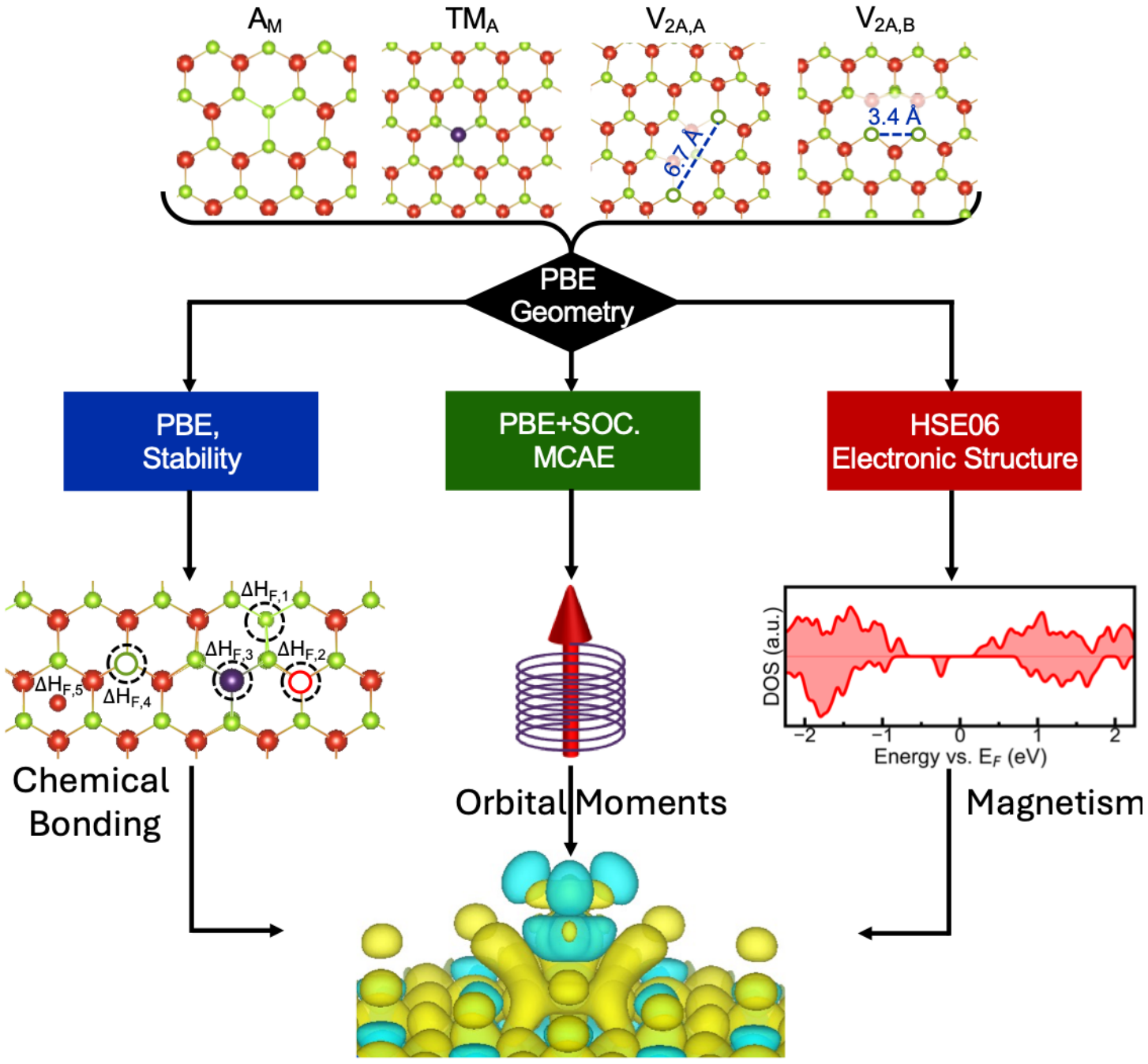

Figure 1. Computational workflow for the DMX database, illustrated with $VSe_2$. PBE-relaxed structures provide the basis for formation-energy and chemical-bonding analyses, the geometry for HSE06 spin-resolved electronic-structure calculations, and the geometry for PBE+SOC calculations used to evaluate magneto-crystalline anisotropy and orbital moments.

### *Defect Stability*

Defect stability is quantified through the formation energy ($E_f$; Figure 2; Methods). All defects are introduced as a single atom per supercell. However, additional calculations are performed for anion vacancies wherein their concentration is varied between 1 and 4 missing anion atoms (concentrations of ~3 to 12%), and enumerated in both spatially dispersed and clustered arrangements to capture defect-defect interactions. These additional calculations are motivated by the prevalence of $V_A$ in experiments on $MX_2$ monolayers such as $MoS_2$.[17,43] As expected, single anion vacancies have the lowest median formation energy of the intrinsic defects (~0.96 eV anion-rich; ~-0.01 eV metal-rich). Normalized per missing anion, the formation energy rises with vacancy number, from 0.96 eV for single to 1.96 eV for four-vacancy configurations (Figure S2). Whether vacancies prefer to cluster is captured by the interaction energy $\Delta E_{\text{int}} = \Delta E_{\text{clustered}} - \Delta E_{\text{dispersed}}$, where $\Delta E_{\text{clustered}}$ is the formation energy of a *n*-vacancy configuration clustered (e.g., pairs for n=2, triplets for n=3, and tetramers for n=4) and $\Delta E_{\text{dispersed}}$ is the dispersed vacancy formation energy at the same n value. Across vacancy counts and chemical-potential limits the standard deviation of $\Delta E_{\text{int}}$ standard exceeds its mean, the clustering preference varies too strongly with host chemistry to identify universal trends.

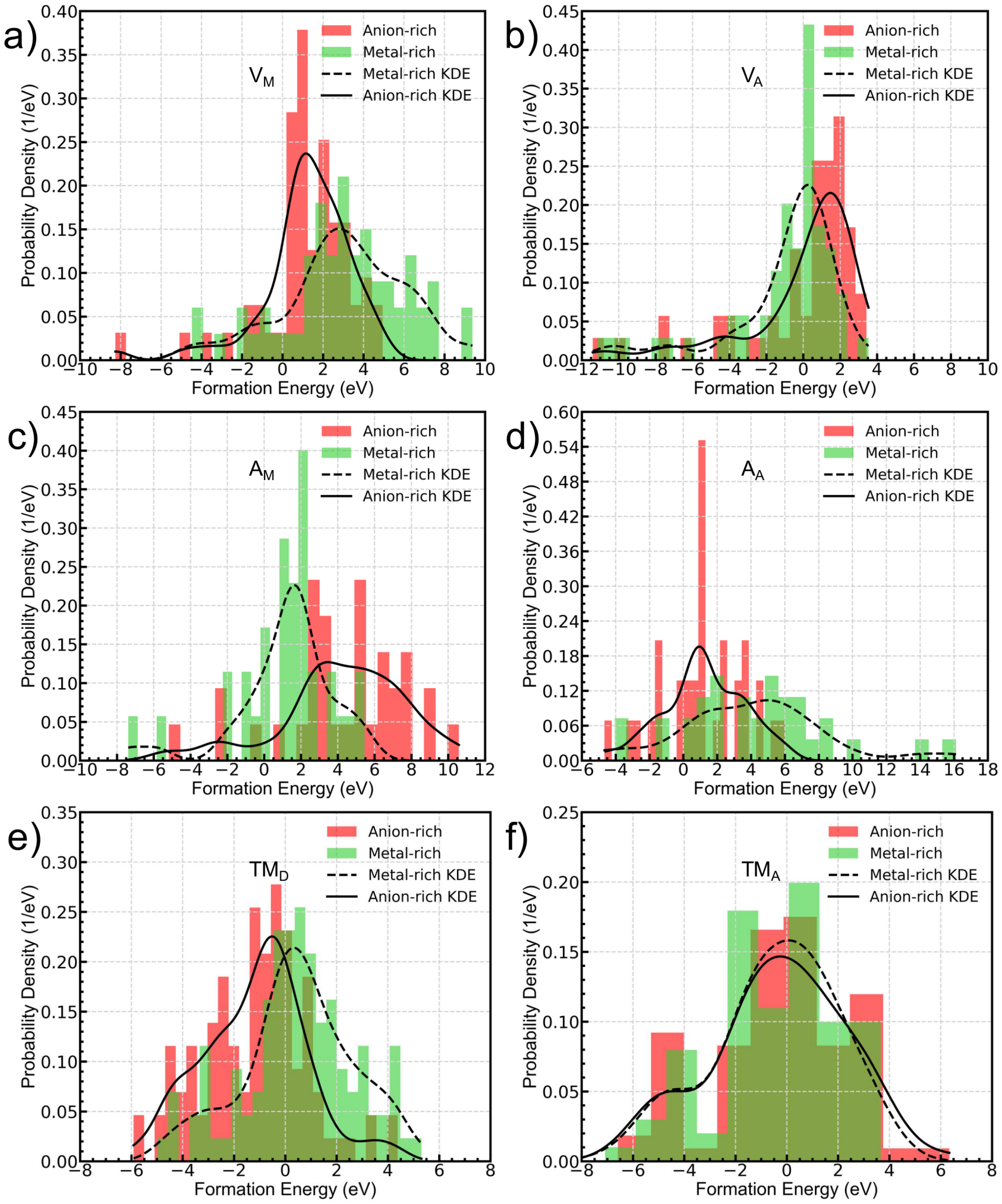

Figure 2. Defect formation energies distributions under anion-rich and metal-rich chemical-potential limits: (a) metal vacancies, $V_M$; (b) anion vacancies, $V_A$; (c) metal-on-anion antisites, $A_M$; (d) anion-on-metal antisites, $A_A$; (e) transition-metal substitutional dopants, $TM_D$; and (f) transition-metal adatoms, $TM_A$. Histograms and kernel-density estimates summarize the sampled configurations. Negative-energy tails must be interpreted with the host-stability and chemical-potential limitations discussed in the text; the histograms are dataset distributions, not equilibrium defect populations.

Metal vacancies show substantially higher median formation energies (~1.28 eV anion-rich; ~3.10 eV metal-rich), consistent with a large energy penalty for severing more bonds at a metal site – although formation energies alone cannot separate bond breaking from accompanying changes in crystal field, exchange, and relaxation. Antisites are the most sensitive to growth conditions (Figure 2c,d): $A_M$ is favored under metal-rich and $A_A$ under anion-rich conditions, with local strain, charge redistribution, and changes in coordination all likely contributing. Some configurations have negative formation energies, which on their own do not imply spontaneous formation, particularly in metastable hosts. Substitutional dopants show a clear dependence on d-electron count. Specifically, within a given host, the formation energy rises by 0.39 eV per d electron, from mean values of -1.64 eV for Ti to 2.95 eV for Cu (metal-rich; Figure S3), and the trend persists when self-substitutions and metastable hosts are excluded. Anomalous values that break the trend (e.g., strongly negative Mo and Re dopant energies) likely arise from metastable 1T hosts rather than from the dopant species itself.

Adatoms, by contrast, show no resolvable dependence on d-electron count, because each species samples only a few hosts and species and host effects cannot be separated. The strongly negative outliers arise from a host's own metal adsorbed on a metastable host (e.g., $RuS_2$, $FeSe_2$, $CuS_2$, $CuSe_2$). These values are referenced to bulk elemental energies, not isolated atoms, and are therefore not adsorption energies. Their contrast with substitutional dopants is consistent with distinct coordination environments, but identifying the dominant bonding mechanism requires comparisons controlled for host composition, adatom site, and reference state. Alkali defects make the contrast between adatoms and dopants explicit (Figure S4). For adatoms, K has the lowest mean formation energy (-2.57 eV, versus -1.80 eV for Na and -1.75 eV for Li), whereas as dopants the order reverses, favoring Li (1.18 eV) over K (4.29 eV). The much larger chalcogen-shell expansion around K dopants (~128 versus 27 mÅ for Li; Figure S5) points to size mismatch as one contributor, but because ionization energy decreases as ionic radius grows from Li to K, the two effects cannot be separated. Out-of-plane height and charge transfer, examined below, provide additional descriptors.

These trends carry methodological caveats. Many C2DB hosts are metastable,[41,42] so the chemical-potential window can shift if a competing compound, rather than the pure element, marks the true thermodynamic boundary[44] – a known source of implausibly stable defects in high-throughput screens.[45] In addition, competing magnetic orderings were not exhaustively sampled, and while defect-induced local moments are physically known and plausible, some sign changes observed between structures more likely reflect convergence to different local minima in spin-configuration space than a true energetic preference.[46] These issues are further compounded by a more basic limitation of semilocal functionals, which are known to misplace defect formation energies in correlated d-electron systems by several tenths of an eV or more relative to diffusion Monte Carlo.[47] Hybrid functionals often reduce, but do not eliminate, this error, at a cost that was prohibitive for relaxing ~600 supercells.[48,49] Uneven sampling represents an additional limitation. For example, interstitials (13 structures per subclass) are the most exposed, as five metastable hosts with implausibly negative formation energies make up nearly 40% of the class and shift its medians by 0.8-1.9 eV, whereas the larger vacancy and antisite classes barely move. Interstitial statistics – in particular – should therefore be read as provisional (Figure S6).

### *Defect Electronic Structure & Magnetic Properties*

The defect-free parents span a broad range of electronic ground states, with band gaps from 0.20 to 4.37 eV (mid-IR to UV). Classified from their HSE06 spin-resolved DOS (Methods), 8 are half-metals and the rest of the ~60 defect-free structures are split evenly between metals and semiconductors. For semiconductors and the gapped channel of half-metals, Figure 3a plots the band-edge spin polarization $P_{edge}$ (Methods) against band gap. The population is strikingly bimodal, clustering near $|P_{edge}| = 0$ and 1, consistent with exchange-driven band-edge splitting that is either well resolved or negligible depending on d-electron count and crystal-field symmetry. The gapped spin channel of the half-metals naturally clusters at $|P_{edge}| = 1$, behaving electronically as a conventional fully spin-split magnetic semiconductor whose band-edge polarization reflects d-band exchange splitting. This baseline matters once defects are introduced: in a host with polarized band edges, defect states appear against an existing spin asymmetry, whereas in an unpolarized host spin polarization near the gap must originate from the defect itself (Figure 4b).

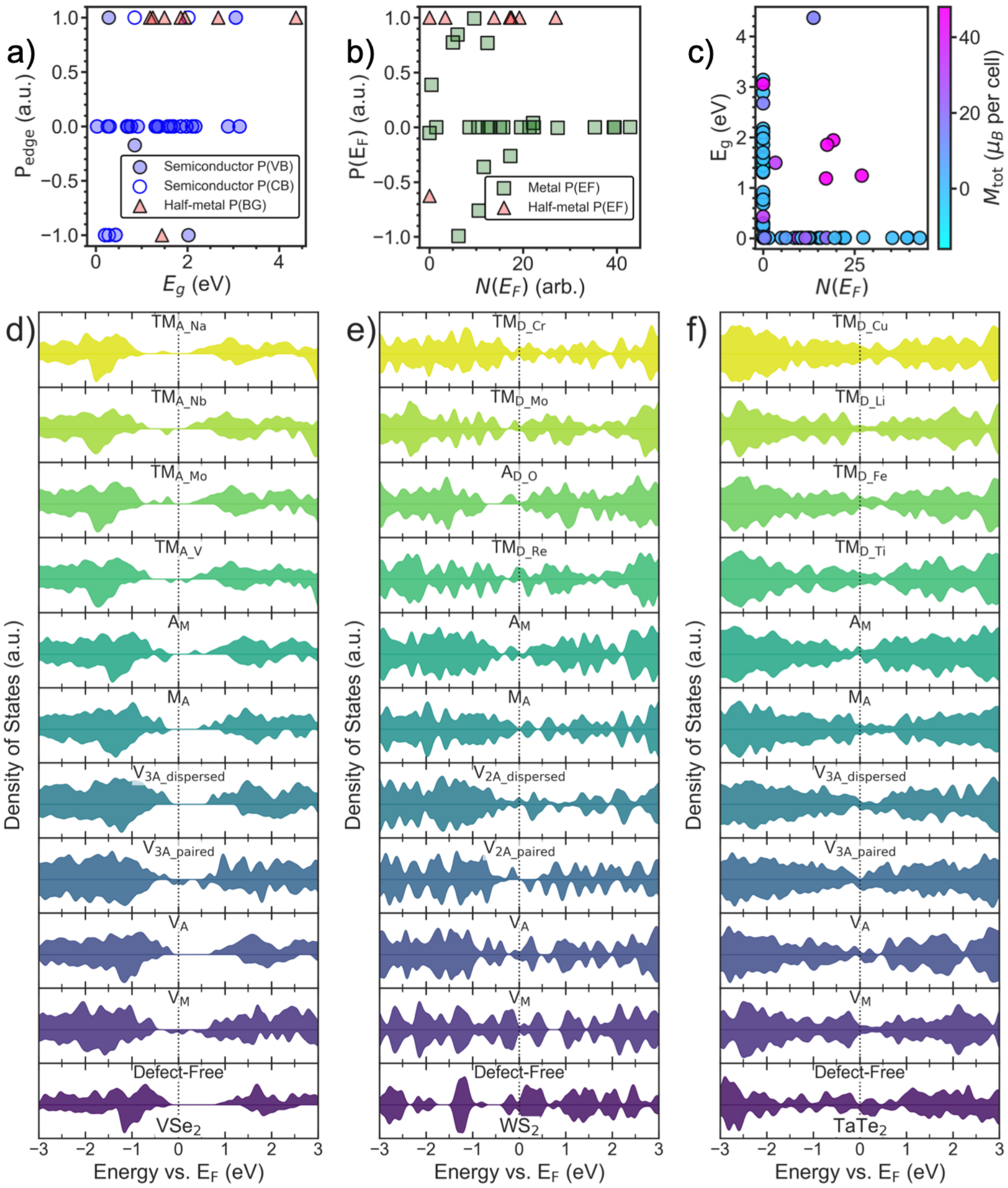

**Figure 3**. Electronic and magnetic landscape of the defect-free parent structures. (a) Band-edge spin polarization versus band gap for semiconductors and the gapped spin channel of half-metals. (b) Fermi-level spin polarization versus DOS at the Fermi level for metals and the metallic spin channel of half-metals. (c) Total magnetic moment versus band gap and DOS at the Fermi-level – half-metals are the only structures with both. (d-f) Representative HSE06 spin-resolved DOS before and after defect introduction.

Compositional trends sharpen this picture. Among hosts, band-edge polarization decreases across the d-block from 3d (mean $|P_{edge}| = 0.71$) to 4d (0.36) hosts and is negligible in 5d and p-block hosts (Figure S7). This progression is consistent with a contraction of exchange interactions with increasing principal quantum number, and likely reflects weaker Hund's coupling and broader bands of the more diffuse 4d and 5d orbitals. Among anions, polarization falls from oxides to tellurides (0.50 to 0.20), consistent with growing p-d covalency as chalcogen p-orbitals become more diffuse with increasing atomic number, which delocalize spin density. However, because $H_{pd}$ alone does not correlate with moment (Figure 4d), covalency should be interpreted as a plausible contributor rather than an established cause. Moreover, the O 2p manifold lies much deeper than the heavier chalcogen p levels, and the oxide-to-chalcogen comparison should therefore be understood as a chemical contrast rather than an extension of the trend.

For metals, the Fermi-level spin polarization ($P(E_F)$, where $P(E_F) = (N_{up} - N_{dn})/(N_{up} + N_{dn})$) spans the full range from -1 to +1 with no simple periodic trend (Figure 3b), reflecting the diversity of d-electron counts and exchange splittings. The metallic spin channel of the half-metals, by contrast, occupies a well-separated population at $|P(E_F)| = 1$, as expected from the classification criterion, since a gap in one spin channel fixes $|P(E_F)| = 1$. Metallic $MX_2$ phases with finite $P(E_F)$ are of potential interest for spin-polarized transport, and half-metals for spin-filtering, although device-level performance also depends on interfaces and finite-temperature effects not treated here.

Figure 3c unifies both semiconductor and metallic spin-channel analyses by mapping the total moment against $N(E_F)$ and band gap. Semiconductors cluster at $N(E_F) = 0$, metals at $E_g = 0$, and half-metals occupy the unique region of parameter space where both a finite gap and a finite $N(E_F)$ coexist through their separate spin channels – a combination that no other electronic class can produce. Semiconductors and metals both span wide ranges of moment, consistent with both itinerant (Stoner-type) and localized (superexchange) routes to magnetism. All half-metallic hosts carry finite moments that, because one spin channel is fully gapped, are constrained to integer values set by electron count rather than by the size of the exchange splitting. Figures 3d-f illustrate the three ways defects perturb the host electronic structure. First, they introduce intra-gap states that appear as sharp DOS features – a necessary but not sufficient condition for the localized centers sought for single-photon emission and spin qubits. Second, they redistribute spectral weight near $E_F$ in metals without necessarily opening or closing a gap. Third, they change spin polarization and magnetic moment in any electronic class by perturbing the local exchange environment.

Figures 4a-c organize the defective structures by $N(E_F)$, colored by the electronic class of the parent. Semiconducting hosts, which cluster at $N(E_F) = 0$, span total moments from zero (~37% of structures) to ~50 μB (Figure 4a). Because total moments include the host contribution, defect-induced changes are quantified through the moment difference $|\Delta M|$ relative to the parent (Figure S8). Semiconducting hosts in which a defect creates a finite $|\Delta M|$ without closing the gap are candidate dilute magnetic semiconductors, although long-range order would require exchange-coupling calculations beyond this work. Two patterns emerge across defect classes (Figure S8). Antisites perturb the moment substantially but in both directions (median $||\Delta M|| = 1.2$-$2.0\ \mu_B$): about a quarter increase $|\Delta M|$ by more than 0.1 $\mu_B$, while more than a third decrease it. Alkali adatoms instead raise $N(E_F)$ with minimal moment change (median $||\Delta M|| = 0.01\ \mu_B$), consistent with donating an s-electron that carries no d-electrons introducing exchange interactions. Alkali dopants change the moment more (median $|\Delta M|$ ~1 $\mu_B$), because substitution also removes a host

metal atom. However, HSE06 over-stabilizes magnetism in metallic TMDs (e.g., predicting that defect-free $NbSe_2$ and $NbS_2$ are magnetic despite contrary results experimentally). Hence, these and later-described magnetic trends should be interpreted with caution.

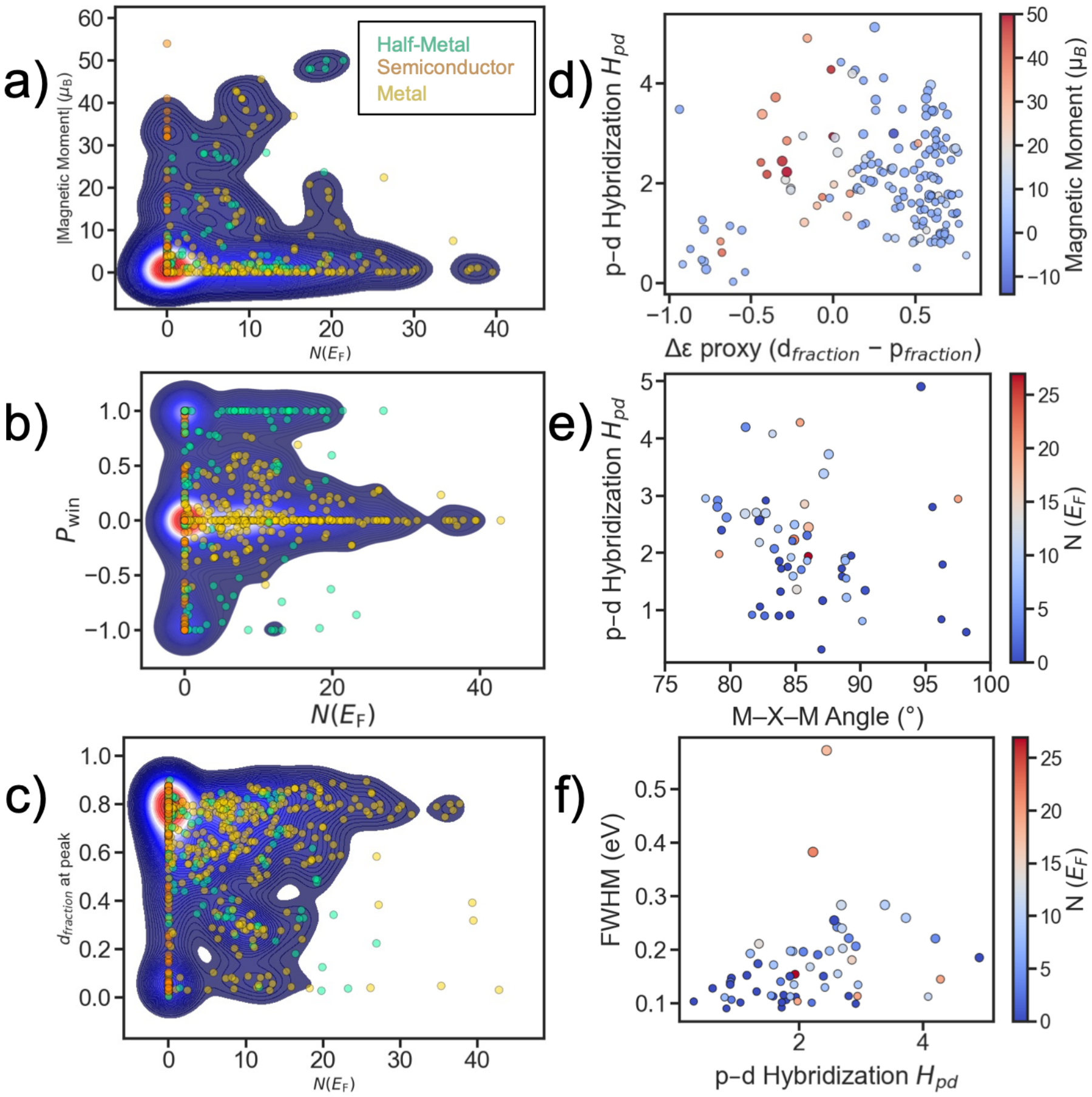

**Figure 4**. Defect-induced electronic and magnetic response across DMX. (a-c) Total magnetic moment (a), signed intra-gap spin polarization $P_{win}$ (b), and d-orbital fraction at the dominant DOS peak, $d_{fraction}$ (c), versus $N(E_F)$, colored by the electronic class of the defect-free parent. (d) p-d hybridization index $H_{pd}$ versus the d-p weight difference, colored by magnetic moment. (e) $H_{pd}$ versus M-X-M bond angle, colored by $N(E_F)$. (f) FWHM of the dominant peak in the DOS versus $H_{pd}$, colored by $N(E_F)$.

In otherwise nonmagnetic semiconducting parents, a subset of defects induce a moment (Figure S8). Transition-metal adatoms and dopants are over-represented among them, and moment-induction is most common in a few hosts (e.g., $CrO_2$, $TiS_2$, and Mo chalcogenides). Most tellingly, the induced moments cluster at integer values consistent with spin-only, Hund's-rule filling of the valence electrons introduced by the defect. For example, Ti adatoms yield 4 μB, with all four valence electrons spin-aligned, rather than the 2 μB of a $d^2$ high-spin configuration. The dominant mechanism is therefore the introduction of maximally spin-polarized valence electrons rather than a collective perturbation of host exchange.

For metallic and half-metallic hosts, most structures carry finite moments (~60% and ~90%, respectively), and defects can enhance or suppress them. The change in $N(E_F)$ correlates with $|\Delta M|$ when pooled across metallic hosts, but only within hosts that are already magnetic; it does not predict whether a defect induces a moment in a nonmagnetic metal, where the d-character of the defect state relative to the host d-band may matter more (Figure S9). In magnetic metallic hosts, defects mostly reduce the moment and quench it in roughly one case in five, concentrated in Ta and W chalcogenides, whereas in nonmagnetic metals about one third of defects induce a moment. Half-metals are comparatively robust, with ~72% retaining $|P(E_F)| \geq 0.9$ after defect introduction. This sensitivity of the magnetic ground state to defect identity in metallic hosts is consequential for applications in spin-polarized transport and magnetoresistance devices, where it is relevant to spin-filtering efficiency in van der Waals heterostructure device.[50,51]

Across defects in semiconducting hosts, ~22% close the gap, almost exclusively in hosts with gaps below ~1.2 eV (Figure S10). Of the rest, ~92% introduce at least one HSE06 intra-gap level and ~70% of these levels are deep (0.25-0.75 of the gap). Deep levels are spin-polarized in 46% of cases, most often for adatoms (73%) and metal vacancies (60%). As single-particle levels in finite supercells, they are a screening guide rather than charge-transition levels. The intra-gap spin polarization $P_{win}$ (Figure 4b; signed to the majority-spin channel; Methods) is weighted toward the extremes, clustering near 0 and $\pm 1$ – reminiscent of the host bimodality in Figure 3a, though over a different energy window. Most defects alter the spin character of states at or near the band edges, while a smaller subset leave the band edges intact and add discrete spin-polarized levels within the gap (Figure S9). These two responses have distinct technological consequences wherein defects that modify band-edge polarization alter the spin character of delocalized states that govern transport and optical selection rules, whereas defects that confine their spin polarization signature to the gap introduce localized spin centers, which pending analysis of their localization and excited state properties represent potential candidates for spin-centers sought in SPE and spin-qubit applications.

The d-orbital fraction at the dominant DOS peak, $d_{fraction}$ (Figure 4c), indicates whether states near the band edge or $E_F$ are d-like, hybridized p-d, or p-like. It spans a similarly wide range in all electronic classes, set mainly by the transition metal and its d-electron count rather than by the host's class. Defect-induced shifts are weaker but class-specific: anion vacancies tend to raise $d_{fraction}$ by removing chalcogen p-states, whereas anion antisites and especially alkali dopants lower it by adding p- or s-like weight that dilute d-orbital character (Figure S11). Figures 4d-f examine how coordination geometry, orbital hybridization, and electronic character relate. The p-d hybridization index $H_{pd}$ (Methods) and the d-p weight difference ($\Delta\varepsilon = d_{fraction} - p_{fraction}$) span wide and largely independent ranges (Figure 4d). Structures with larger $\Delta\varepsilon$, where d-states dominate near $E_F$, show a weak but significant tendency toward lower moments, suggesting that d-dominated states in these systems are itinerant rather than strongly exchange-split. $H_{pd}$ itself does not correlate with moment, so moment magnitude reflects a combination of d-electron count, crystal-field splitting, and defect configuration rather than a single hybridization descriptor.

Figure 4e plots $H_{pd}$ against the M-X-M bond angle, the geometric variable most directly tied to the superexchange pathway, as it determines the orbital overlap integral between the metal d-orbitals and the bridging anion p-orbital that mediates the exchange interaction. Angles span 76-97°, set mainly by anion chemistry (oxides largest, tellurides smallest) rather than by 1H versus 1T coordination. A weak rank correlation between angle and $H_{pd}$ indicates a modest geometric contribution to hybridization, but the large variance at any given angle shows that d-electron count and chalcogen identity modulate hybridization independently, and metallic character is spread across the full angle range. Individual descriptors – $H_{pd}$, $\Delta\varepsilon$, and bond angle – thus each carry partial, often weak, information, and none alone predicts the electronic and magnetic ground state. Figure 4f relates $H_{pd}$ to the width (FWHM) of the dominant DOS peak. The two correlate positively: states with stronger p-d mixing spread over a wider energy range, whereas weakly hybridized states appear as narrow features. Narrow intra-gap peaks are consistent with energetically confined defect levels. Both extremes, and the continuum between them, are represented in DMX, allowing these relationships to be examined across the full range of electronic character. However, width alone does not establish spatial localization, and real-space analysis such as the charge deformation densities are also provided for each DMX structure (Figure S12).

Spin-orbit coupling (SOC) and magnetic anisotropy is essential for magnetism in 2D: isotropic exchange cannot sustain long-range order at finite temperature. DMX therefore includes noncollinear PBE+SOC calculations of the magneto-crystalline anisotropy energy (MCAE) per 4x4x1 supercell wherein positive values denote a perpendicular and negative values an in-plane easy axis. MCAE sets the easy axis and the barrier pinning the moment to it, a prerequisite for finite-temperature order, although the ordering temperature also depends on exchange interactions not computed here. Figure 5a shows the defect-induced changes to MCAE. Most structures are nonmagnetic or have near-zero MCAE; among those with significant anisotropy, in-plane easy axes dominate, reaching ~-100 meV per supercell for $MX_2$ phases such as $MnTe_2$ and $RuS_2$ (Figure S13).

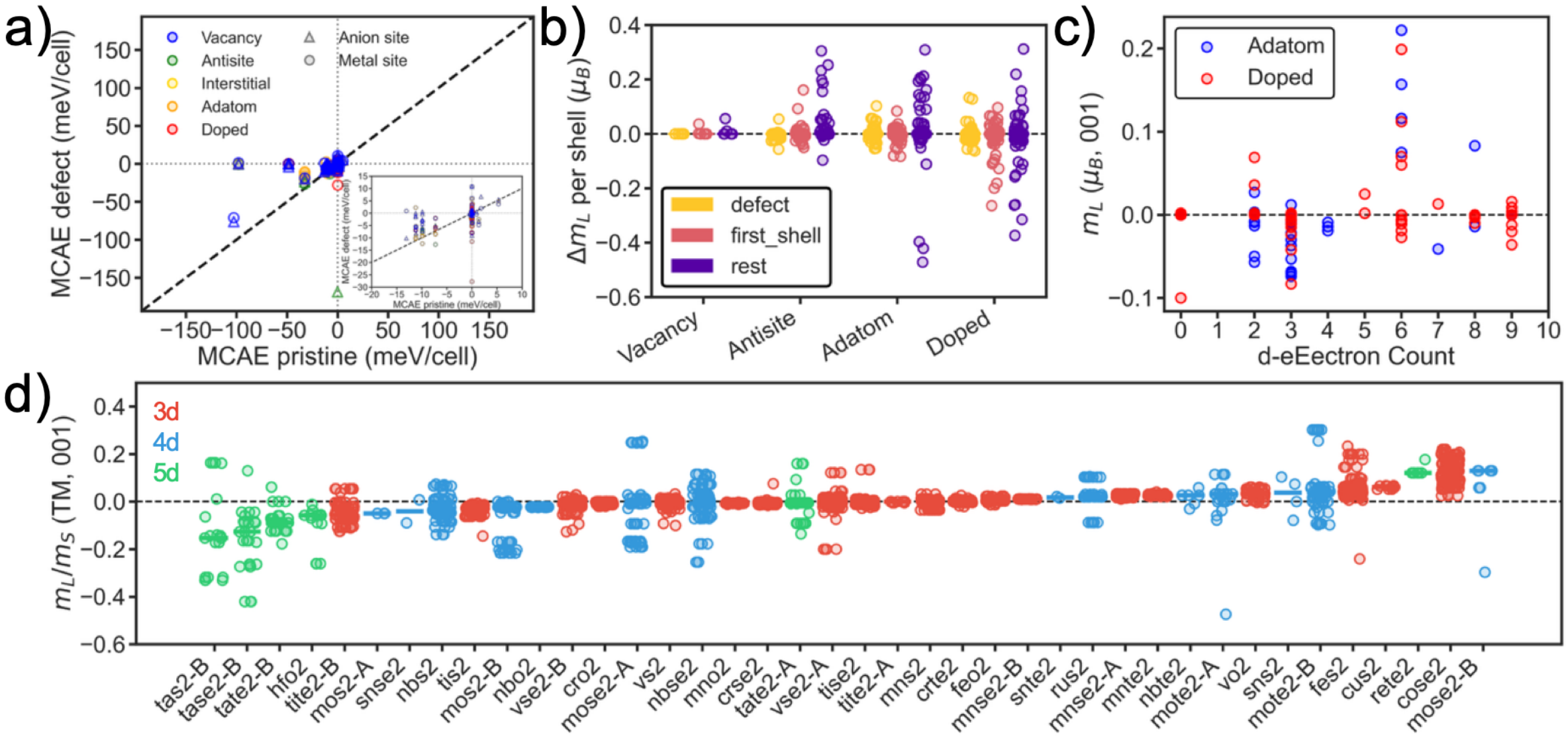

**Figure 5**. Magnetic anisotropy and orbital moments. (a) Defect-induced change in MCAE by defect class; positive values denote a perpendicular easy axis. (b) Change in host orbital moment by defect class. (c) Orbital moment of substituent atoms versus d-electron count for adatoms and dopants. (d) Site-resolved $m_L/m_S$ by host period.

Defect-induced changes to MCAE fall into two regimes. In strongly anisotropic hosts, such as the chromium tellurides and manganese selenides, defects almost uniformly reduce MCAE, whereas in hosts with no notable intrinsic anisotropy they can increase its magnitude by tens of meV. Suppression is the more intuitive case: anisotropy in the Cr and Mn hosts arises from SOC acting on an ordered magnetic sublattice – with substantial ligand contributions in the tellurides – and a point defect disrupts the local coordination and symmetry that support it with few exceptions (e.g., anion antisites deepening the in-plane preference of $CrSe_2$ from -7.3 to -12.7 meV). Metal vacancies appear most destructive, likely because they remove a magnetic site outright. Consistent with this, defects that introduce new atomic character (antisites, adatoms, dopants) alter the host orbital moment, whereas vacancies leave the surviving orbital moments largely unchanged (Figure 5b), suggesting that vacancy-induced reductions arise mainly from lost magnetic sites rather than modified orbital moments.

Enhancement is clearest in the tantalum chalcogenides, which have strong SOC but no MCAE before defect introduction because they are nonmagnetic. Cu doping makes the host itself magnetic, and the strong SOC of Ta then yields substantial in-plane anisotropy (-8.0 and -11.5 meV per supercell in $TaS_2$-B and $TaSe_2$-B). In some cases intrinsic defects (e.g., metal-on-chalcogen antisites in $WS_2$) can similarly convert a non-magnetic structure to magnetic, and by virtue of having strong SOC simultaneously yield high MCAE (e.g., -33.5 meV). Magnetic transition-metal adatoms (e.g., Ni or Fe) can even induce a perpendicular easy axis, consistent with their axial coordination, which preserves orbital degeneracy and allows a larger unquenched orbital moment along the surface normal (Figure 5c). Across dopants and adatoms, $m_L$ follows d-band filling – antiparallel to the spin moment below half-filling and parallel above it (Hund's third rule) – and peaks at $d^6$, where Fe carries the largest orbital moment in the dataset (up to 0.22 μB), with adatoms exceeding dopants of the same element due to the axial coordination above the plane preserving orbital degeneracy while substitutional dopants quench it.

Across the full dataset, the orbital signatures are largely host-dependent (Figure 5d). Site-resolved $m_L/m_S$ spans from antiparallel (~-0.3) to parallel (~+0.2), with the sign set by d-band filling in accordance with Hund’s third rule, but its magnitude does not track the host period: 5d hosts, despite stronger atomic SOC, show no systematically larger $|m_L/m_S|$ than 3d hosts. This suggests that the crystal field, rather than SOC strength alone, governs how much orbital moment survives, so defect-induced MCAE depends as much on local coordination as on atomic number. Consistently, the hosts with the largest orbital-moment anisotropy (e.g., $FeO_2$, $FeS_2$, $CrTe_2$, $MnSe_2$; Figure S14) are among those with the largest |MCAE|, as expected from the second-order SOC picture in which anisotropy energy follows the directional dependence of the orbital moment. Hence, the ordering cuts across periods rather than following them.

### *Chemical Bonding in $MX_2$ phases with Defects*

Figures 2-5 establish how defects affect stability, the DOS, spin polarization, and magnetic properties, but not the local mechanism behind these changes. Figure 6 addresses this question directly through Bader charge analysis, which provides atom-resolved charge transfer $\Delta q$, or the deviation of each atom's electron count from its neutral reference wherein positive values denote net electron donation and negative values net electron acceptance. DMX additionally provides the three-dimensional charge deformation density for every structure – the difference between the self-consistent charge density and a non-self-consistent superposition of neutral atomic densities – resolving the same redistribution in real space to depict bond-centered accumulation and orbital directionality (Figure S12 for example structures, interactive visualization available for each structure on the DMX server). Together, this helps construct a picture of how each defect type disturbs the local charge balance of the $MX_2$ lattice, revealing a hierarchy of charge transfer responses that is deeply connected to both the thermodynamic stability landscape and the electronic and magnetic properties.

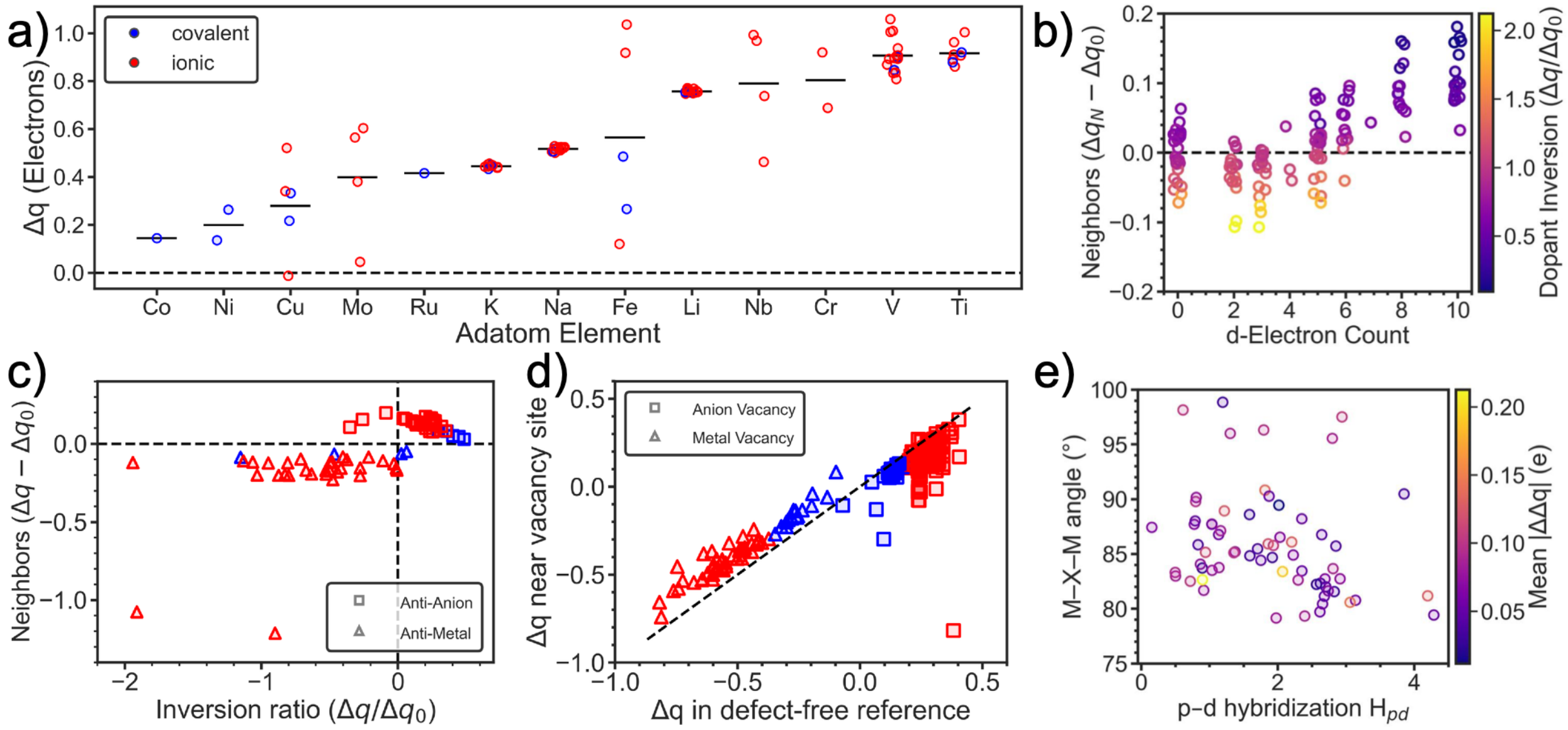

**Figure 6**. Defect-induced charge redistribution from Bader charge analysis ($\Delta q$). We define structures with $|\Delta q| \geq 0.48$ e as ionic and others as covalent. This is an empirical, charge-based label used to group the data, and not based on a rigorous definition of ionic versus covalent bonding. (a) $\Delta q$ of adatoms by element; bars mark species means. (b) Neighbor response $\Delta\Delta q$ (change in mean $\Delta q$ of the six nearest neighbors relative to the pristine reference) versus dopant d-electron count, colored by inversion degree $\Delta q/\Delta q_0$, for cation-site substitutional dopants. (c) Neighbor response versus inversion degree for $A_M$ and $A_A$. (d) $\Delta q$ of atoms neighboring a vacancy versus their defect-free reference value for anion- and metal-vacancy sites; the diagonal marks zero redistribution. (e) M-X-M bond angle versus $H_{pd}$ (HSE06) for vacancy structures, colored by mean $|\Delta\Delta q|$ of vacancy neighbors.

One of the clearest periodic trends in the dataset is a hierarchy of adatom charge donation (Figure 6a). Across 84 adatom structures spanning 13 elements, every adatom but one donates charge to the host – the exception, Cu on $NbTe_2$, is essentially neutral (-0.01 e) – with mean $\Delta q$ ranging from 0.15 e for Co to 0.92 e for Ti. Alkali adatoms donate electrons by surrendering their single valence s-electron to the host through a near-ionic process. Li sits closest to the surface (mean adsorption height 1.43 Å) and donates the most charge ($\Delta q = 0.76$), while Na and K sit progressively further away (1.95 and 2.46 Å) with decreasing charge transfer (0.52 to 0.45 e) despite lower ionization energy (Figure S15). This finding suggests that atomic size and the resulting adatom geometry – rather than ionization energy alone – controls the degree of alkali charge transfer by setting the orbital overlap available at the surface.

The richest behavior belongs to the transition-metal adatoms, whose position along this donor hierarchy appears to be set not by electronegativity alone but also by d-orbital filling. Early transition metals (e.g., Ti, V, Cr) donate the most, consistent with partially empty d-shells whose frontier states hybridize readily with the unoccupied conduction band states of the $MX_2$ host, allowing electron density to flow from the adatom d-manifold into the surface and placing these species on the donor side. Donation weakens through the middle of the series (e.g., Mo, Ru, Fe) and is smallest for the late transition metals (e.g., Co, Ni, Cu), consistent with their more filled d-shells having less capacity to give up charge, although several species are only represented by 1 or 2 adatoms. Within a given species, $\Delta q$ can vary substantially from host to host. For example, Fe spans roughly 0.1 to 1.0 e – indicating that the host environment modulates, but does not reverse, the donor character of the adatom. Substitutional dopants show a related but more constrained response (Figure 6b). We quantify it through the inversion degree ($\Delta q/\Delta q_0$), the ratio of the dopant's charge transfer to that of the host atom it replaces, and the neighbor response ($\Delta\Delta q$), the change in mean $\Delta q$ of the six nearest neighbors relative to the pristine cell. Across all cation-site dopants, none inverts: every dopant retains the donor character of the host cation it replaces ($\Delta q/\Delta q_0$ = 0.10-2.12), while the magnitude of its charge transfer varies by more than an order of magnitude. The cation site therefore fixes the sign of charge transfer, while the dopant’s identity sets its magnitude.

The d-electron count organizes this variation. The inversion degree is largest for early transition-metal dopants (median ~1.2 for $d^2$ and $d^3$), which donate more charge than the host metal they replace, and falls steadily with d-filling to 0.73 at $d^6$, 0.52 at $d^8$, and 0.36 for closed-shell $d^{10}$ dopants, which retain substantially more charge than the host cation. Alkali ($d^0$) dopants are intermediate (median 0.81), donating roughly 80% as much charge as the replaced metal. The neighbor response mirrors this trend: $\Delta\Delta q$ is slightly negative for early transition metals (median ~ -0.02 e for $d^2$-$d^4$), near zero at $d^5$, and rises to ~+0.1 e for $d^8$ and $d^{10}$ dopants. Dopants that donate more than the host thus leave the surrounding anions slightly more electron-rich, whereas dopants that donate less leave them electron-poorer – a local charge-balance response visible in the color scale of Figure 6b. This charge balance is also connected to stability: across cation site dopants, a higher inversion degree correlates with a lower formation energy (Figure S16), indicating that dopants able to donate charge as readily as the host cation, or more so, tend to be more stable on its site.

Antisites, which place an atom on the site of its chemical opposite, respond asymmetrically (Figure 6c). Metal-on-anion antisites retain their donor character (33 of 35 have a negative inversion degree; median -0.63), donating charge where the native anion would have accepted it, whereas anion-on-metal antisites take on weak donor character (31 of 34 positive; median +0.24). The charge state thus appears set largely by elemental identity for metals but partly by lattice site for anions. In both cases the neighbors compensate (median $\Delta\Delta q$ ~-0.13 to -0.16 e for $A_M$; ~+0.13 e for $A_A$). As with dopants, the inversion degree of $A_A$ correlates negatively with formation energy, weakening under anion-rich conditions, while $A_M$ shows a weaker opposite trend (Figure S16).

Vacancies produce the complementary response (Figure 6d). When an atom is removed from the $MX_2$ lattice, its bonds are severed and the electrons formerly shared across them must redistribute among the surviving neighbors. Most neighbors stay close to their defect-free charge (median $|\Delta\Delta q|$ = 0.08 e), but the direction of the shift depends on the missing species. Around anion vacancies, the most stable defect class, neighboring metals donate less (median $\Delta\Delta q$ = -0.08 e), retaining electrons formerly shared with the missing chalcogen; around metal vacancies, neighboring anions accept less (+0.12 e). This metal-centered reconstruction around anion vacancies is consistent with the metal dangling-bond character commonly associated with the intra-gap states of chalcogen vacancies in semiconducting $MX_2$ phases.

We conclude our chemical bonding analysis by asking a broader question: is there a single geometric variable that predicts how susceptible a given $MX_2$ host is to charge perturbation, regardless of which defect is introduced? We explore this in Figure 6e by plotting the M-X-M bond angle against $H_{pd}$, colored by the mean $|\Delta\Delta q|$. However, neither the M-X-M angle nor $H_{pd}$ alone shows a statistically significant correlation with mean $|\Delta\Delta q|$, indicating that coordination geometry and hybridization do not, on their own, determine a host’s susceptibility to charge perturbation. The same holds for other host descriptors such as d-electron count or anion identity.

Susceptibility more likely reflects these factors acting together, along with defect-specific charge-transfer mechanisms, and cannot be collapsed into a single geometric descriptor. The bond angle nonetheless remains a physically motivated first-pass screening variable, with DMX providing the multivariate data needed to develop more quantitative predictive relationships.

## Conclusion

In conclusion, we have presented DMX, a database that pairs PBE-level defect structure, stability, and Bader charge-transfer analysis with HSE06-level spin-resolved electronic structure and PBE+SOC magnetic anisotropy across roughly 600 defective configurations of monolayer $MX_2$ phases. These configurations are built on defect-free hosts encompassing semiconductors, metals, and half-metals – a combination of chemical breadth and multi-fidelity, multi-property characterization largely absent from existing defect datasets. All structures, energies, densities of states, charge densities, and bonding descriptors are openly available through the DMX server. The recurring lesson of our analysis is that no single descriptor – whether d-electron count, bond angle, p-d hybridization, or ionization energy – reliably predicts the full scope of defect physics and chemistry on its own. DMX thus separates where informed intuition can reliably predict defect physics and chemistry, and where it falls short.

Examples of trends that follow from simple physics and chemistry include a bimodal split in band-edge polarization of the defect-free hosts consistent with exchange physics rather than forming a continuum, substitutional dopants that retain the charge-transfer sign of the host cation, with a magnitude ordered by d-electron count and correlated with formation energy, dopant formation energies that rise with d-electron count within a given host, an adatom donor hierarchy ordered by d-shell filling, defect-induced moments in non-magnetic semiconducting hosts that cluster at integer values consistent with Hund-like filling, and defects that tend to reduce magnetic anisotropy in strongly anisotropic hosts but can induce it in nonmagnetic hosts with strong spin-orbit coupling. At the same time, broad host-dependent distributions within each defect class show that these trends cannot be reduced to simple rules – a consideration for any application that relies on a specific defect response. These include everything ranging from deep spin-polarized levels, which DMX identifies as candidates for further excited-state screening, to spin-polarized transport in half-metals. Looking forward, the PBE energetics and HSE06 electronic structure, together with the structures, charge densities, and bonding descriptors provided for every configuration, offer a testbed for predictive models of defect response, including those used to interpret defect signatures in automated experiments.

## Methods

All DFT calculations were spin-polarized and performed with the plane-wave projector augmented wave (PAW) method as implemented in the Vienna ab initio simulation package (VASP).[52-56] Defect-free parent monolayers were taken from the Computational 2D Materials Database (C2DB)[41,42] and converted into 4 x 4 x 1 supercells (~48 atoms) with 15 Å vacuum spacing. Atomic positions were relaxed with the PBE functional[39] until residual forces were below 0.02 eV/Å using a plane-wave cutoff of 800 eV and a 4x4x1 Monkhorst-Pack k-point mesh. As discussed in the main text, competing magnetic orderings were not directly sampled to determine the exact magnetic ground state, and the default relaxed spin-polarized structure was used. Defect formation energies were calculated from the PBE total energies using Eq. 1 as implemented in the Spinney package[57] via the standard supercell formalism using equation 1:

$$\Delta E_f = E_{defect} - E_{pristine} - \sum_i n_i \mu_i$$

where $E_{defect}$ and $E_{pristine}$ are the total DFT energies of the defective and defect-free supercells, respectively; $n_i$ is the number of atoms of species i added (positive) or removed (negative) to create the defect; and $\mu_i$ is the corresponding chemical potential.[58] The chemical potential limits – defining the anion-rich and metal-rich extremes – are determined from the thermodynamic stability window of the host $MX_2$ compound, with elemental reference energies taken from the standard DFT ground states of the constituent species. All defects were treated in their neutral charge state, and chemical-potential limits were determined from the stability window of each host as described in the main text, with elemental reference energies computed at the same level of theory.

Bader charges were obtained from single-point PBE calculations on the relaxed geometries using the same settings, and partitioned using the zero-flux surface criterion.[59] Defect and pristine sites were matched using minimum-image in-plane distances with a 0.4 Å tolerance, with defect type and species identified from the structure definition. Antisites whose swapped atom relaxed more than 0.4 Å from its nominal site (11 structures) were excluded, and neighbor responses in a few strongly reconstructed hosts ($CuS_2$, $CuSe_2$, $HfO_2$, $SnO_2$, $ZrO_2$, $GeTe_2$) are less reliable. Charge deformation densities were obtained as the difference between the self-consistent PBE charge density and a non-self-consistent superposition of neutral atomic charge densities on the same geometry and grid, and were converted and compressed to .json and .bin volumetric files for interactive visualization on the DMX server.

Spin-resolved electronic structure was computed with the HSE06 screened hybrid functional[60] as single-point calculations on the PBE-relaxed geometries. These calculations used a Γ-centered 4x4x1 mesh, supplemented with zero-weighted Γ, M, and K points to resolve band edges at the high-symmetry points. Total magnetic moments were obtained from the k-weighted band occupations of each HSE06 run. For the defect-level map, defect-cell and pristine densities of states were aligned on the anion semicore s band of atoms far from the defect, and intra-gap levels were identified as k-averaged defect bands lying more than 0.1 eV inside the pristine band edges. Electronic classification is performed on HSE06-level spin-resolved densities of states (DOS), which provides a common basis for the present comparisons. A structure is classified as a semiconductor when both spin channels exhibit a finite gap; as a metal when both spin channels carry finite DOS at the Fermi level ($E_F$); and as a half-metal when one spin channel is gapped while the other remains metallic. MCAE energies and orbital moments were computed from noncollinear PBE calculations with SOC with the magnetization along the [100], [010], and [001] directions. The MCAE definition and sign convention are given in the main text. Given this sampling, we discuss trends and values above ~1 meV per supercell rather than sub-meV differences.

## Data Availability

The DMX database will be made publicly available at a permanent domain upon publication of this work. In the interim, data are available from the corresponding author upon reasonable request.

## Acknowledgements

This work was carried out at Oak Ridge National Laboratory's Center for Nanophase Materials Sciences, a U.S. Department of Energy Office of Science User Facility. A.S.F. acknowledges the support from the Alvin M. Weinberg Fellowship at Oak Ridge National Laboratory. Initial calculations by P.K. and data analysis performed by M.L.P. on the collected data were supported by the Artificial Intelligence Initiative, as part of the Laboratory Directed Research and Development Program of Oak Ridge National Laboratory. Calculations were performed using a combination of the Compute and Data Environment for Science (CADES) at Oak Ridge National Laboratory, and the National Energy Research Scientific Computing Center (NERSC), a DOE Office of Science User Facility. Both CADES and NERSC calculations were supported by the Office of Science of the U.S. Department of Energy under contract numbers DE-AC02-05CH11231 using award BES-ERCAP0031213 (NERSC) and DE-AC05-00OR22725.

# Supplementary Information
# Imperfections by Design: The DMX Database of Defect Physics & Chemistry in Monolayer 2D Materials

Addis Fuhr,[1] Panchapakesan Ganesh,[1] Paul R. C. Kent,[2] Massimiliano Lupo Pasini,[2] Bobby G. Sumpter[1]

[1]Center for Nanophase Materials Sciences, Oak Ridge National Laboratory, Oak Ridge, Tennessee 37831, United States
[2]Computational Sciences and Engineering Division, Oak Ridge National Laboratory, Oak Ridge, Tennessee 37831, United States
*Correspondence: fuhras@ornl.gov

**Crystal Phase Classification of $MX_2$ Host Structures**

| 1H Phase | 1T Phase |
| --- | --- |
| cose2 | crse2 |
| cro2 | crte2 |
| fese2 | cus2 |
| ges2 | cuse2 |
| gete2 | feo2 |
| hfo2 | irte2 |
| mns2 | mno2 |
| mnse2-A | mnse2-B |
| mnte2 | mos2-A |
| mos2-B | mose2-B |
| mose2-A | mote2-A |
| mote2-B | nbo2 |
| nbs2 | nbte2 |
| nbse2 | pbse2 |
| rete2 | pbte2 |
| sno2 | rus2 |
| snse2 | sns2 |
| tas2-B | snte2 |
| tase2-B | tas2-A |
| tate2-A | tase2-A |
| tis2 | tate2-B |
| tite2-B | tise2 |
| vo2 | tite2-A |
| vse2-A | vs2 |
| ws2-A | vse2-B |
| wse2-B | vte2 |
| wte2 | ws2-B |
| zro2 | wse2-A |
| zrs2 | wte2-B |
| zrte2 | zrse2 |

**Table S1**. List of Defect-Free “Parent Structures”

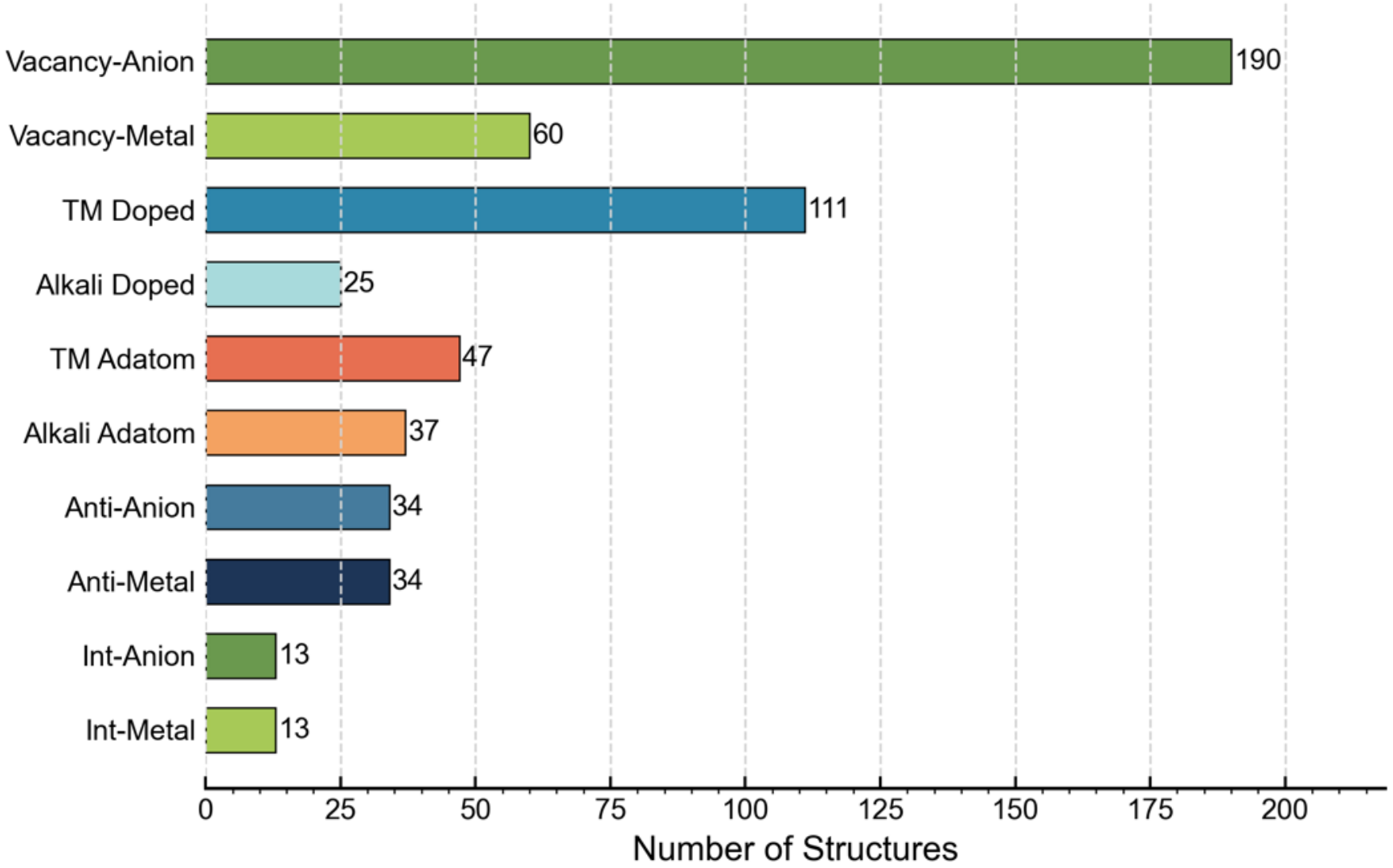

**Figure S1**. Statistical distribution of defect-types.

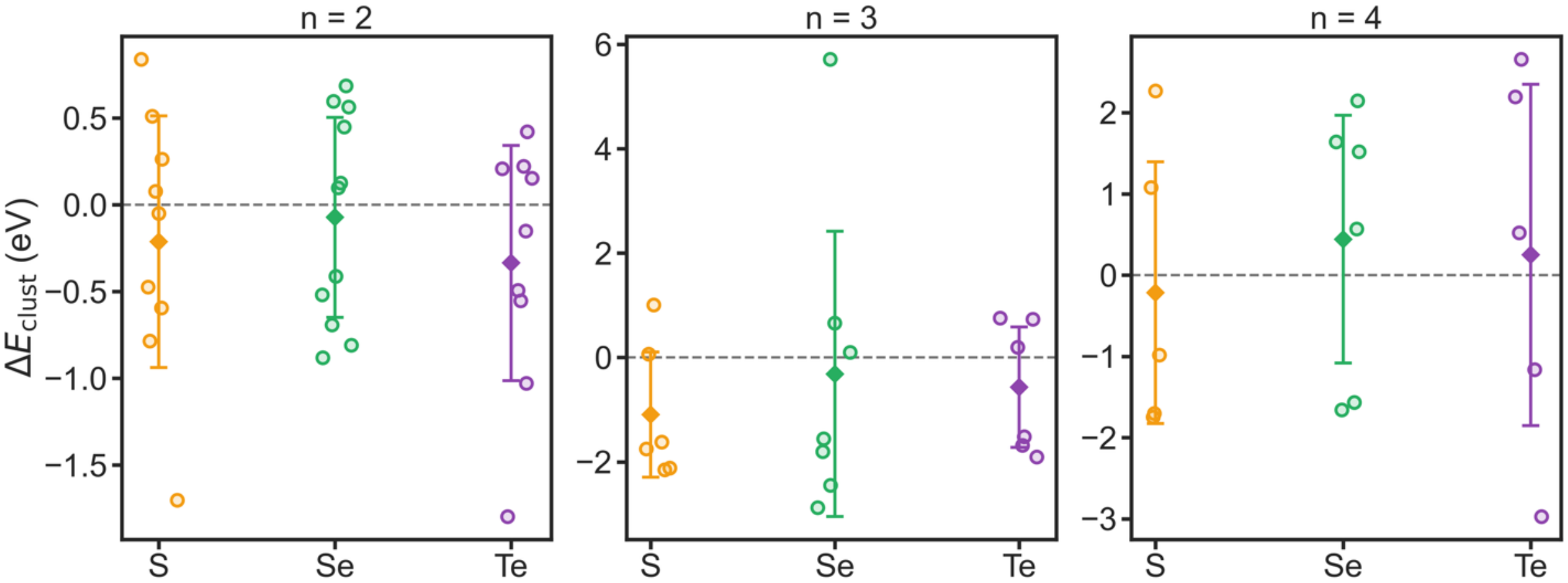

**Figure S2**. Impact on chalcogen-type and phase on vacancy clustering interactions.

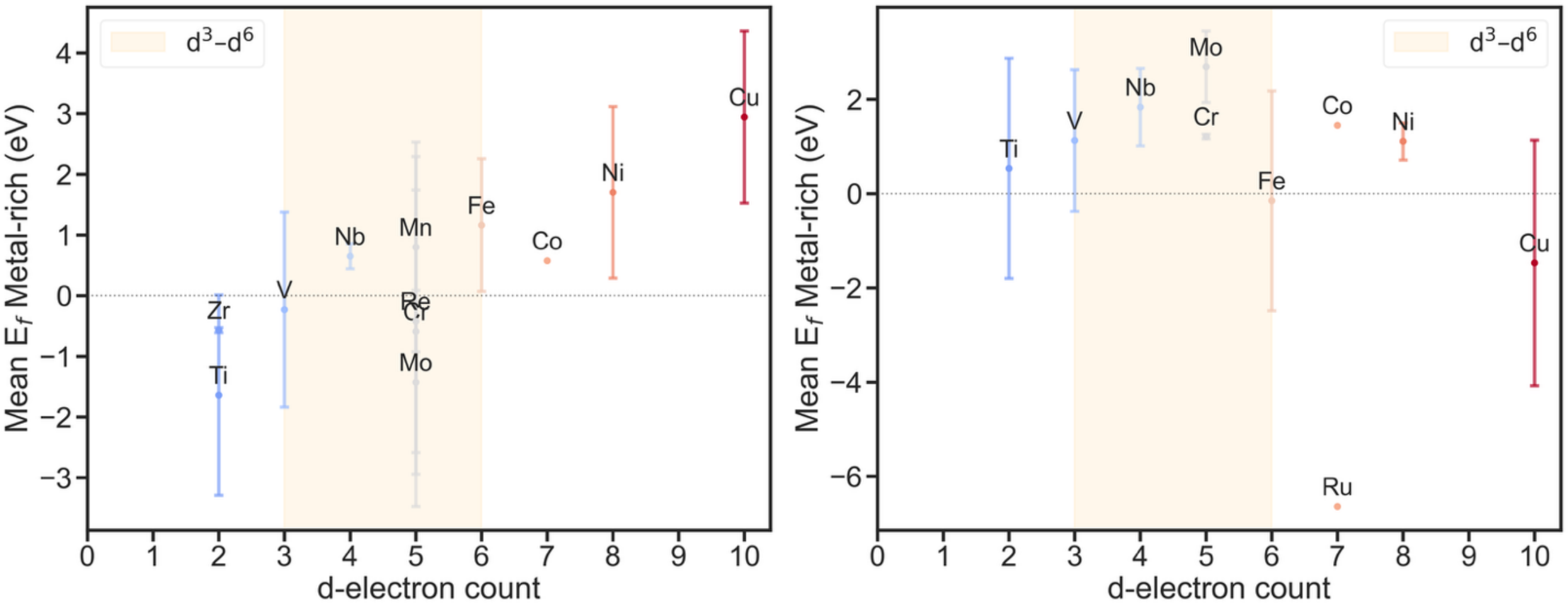

**Figure S3**. Correlation between transition metal dopant (a) or adatom (b) d-electron count and formation energy.

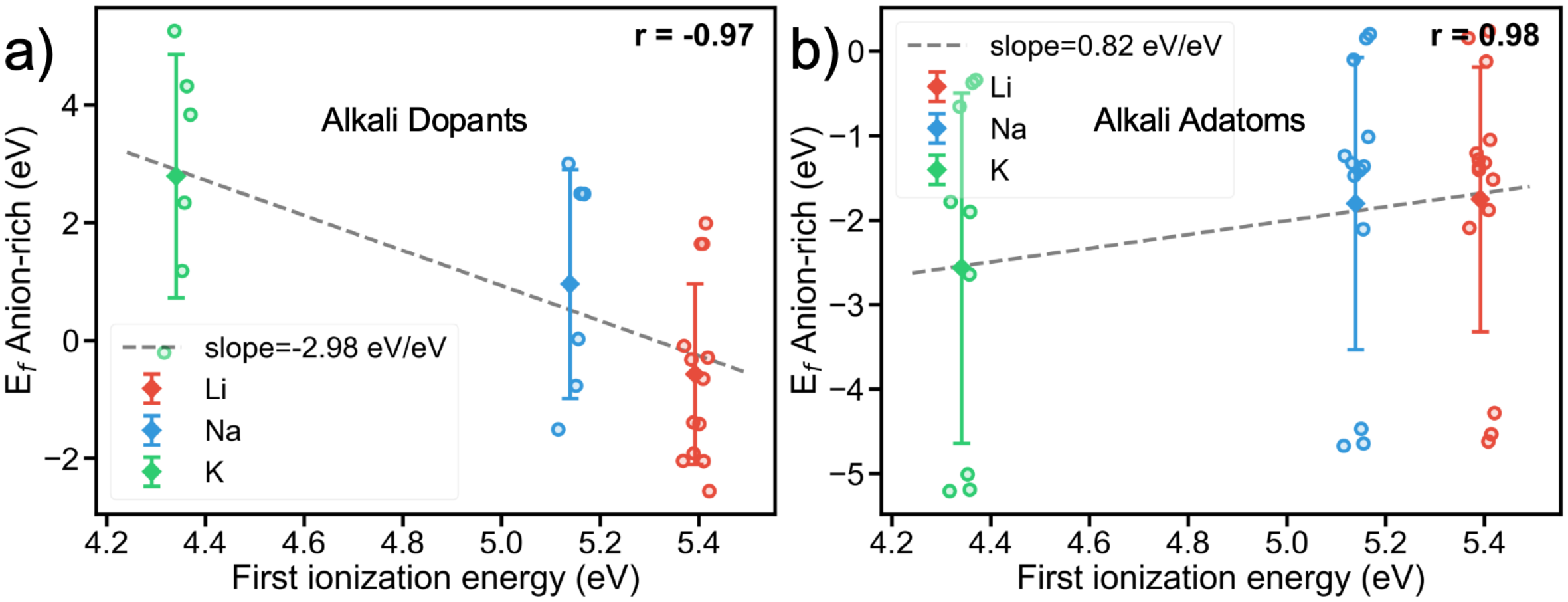

**Figure S4**. Correlation between alkali ionization energy and dopant (a) or (b) adatom formation energy.

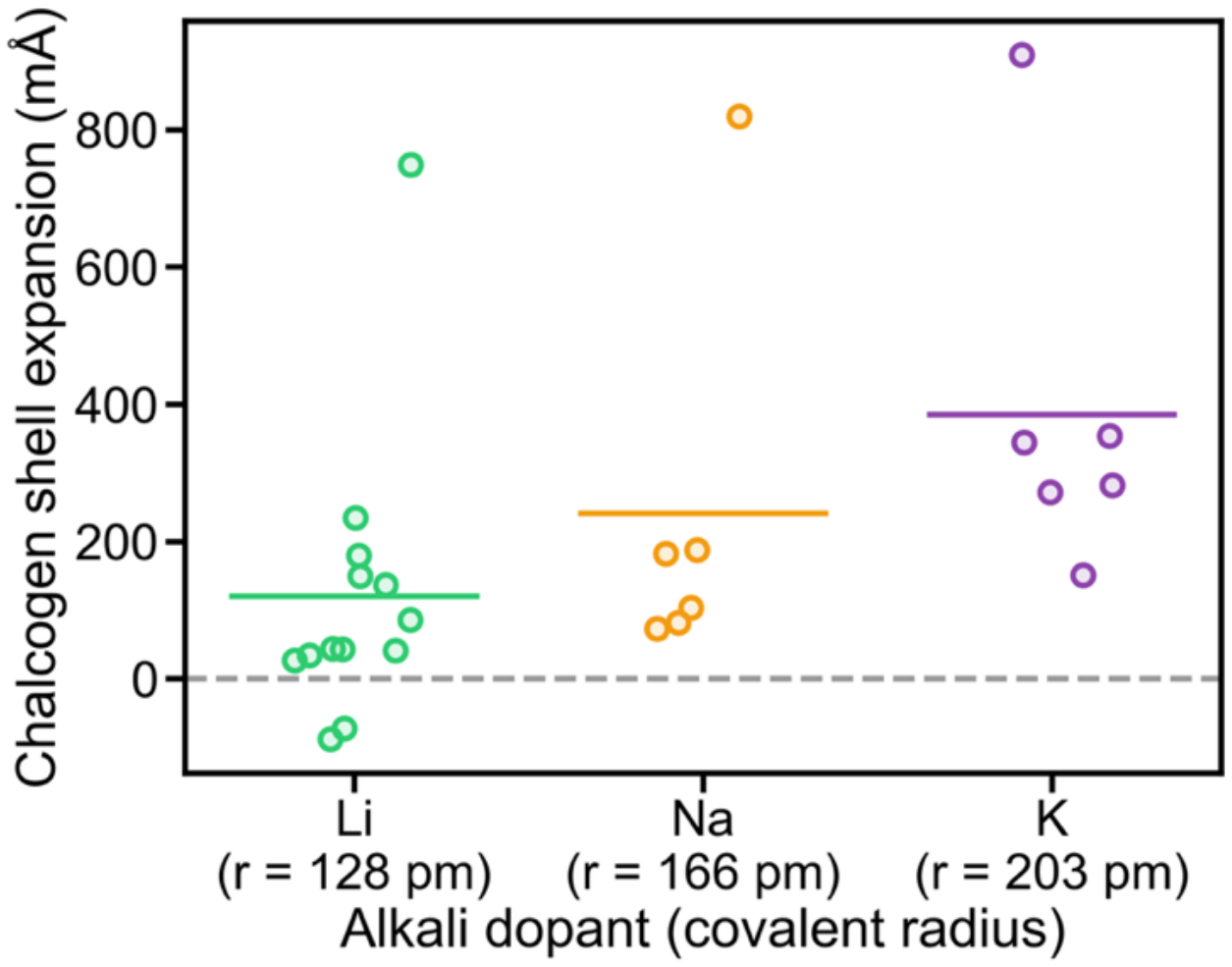

**Figure S5**. Correlation between atomic distortion around alkali type.

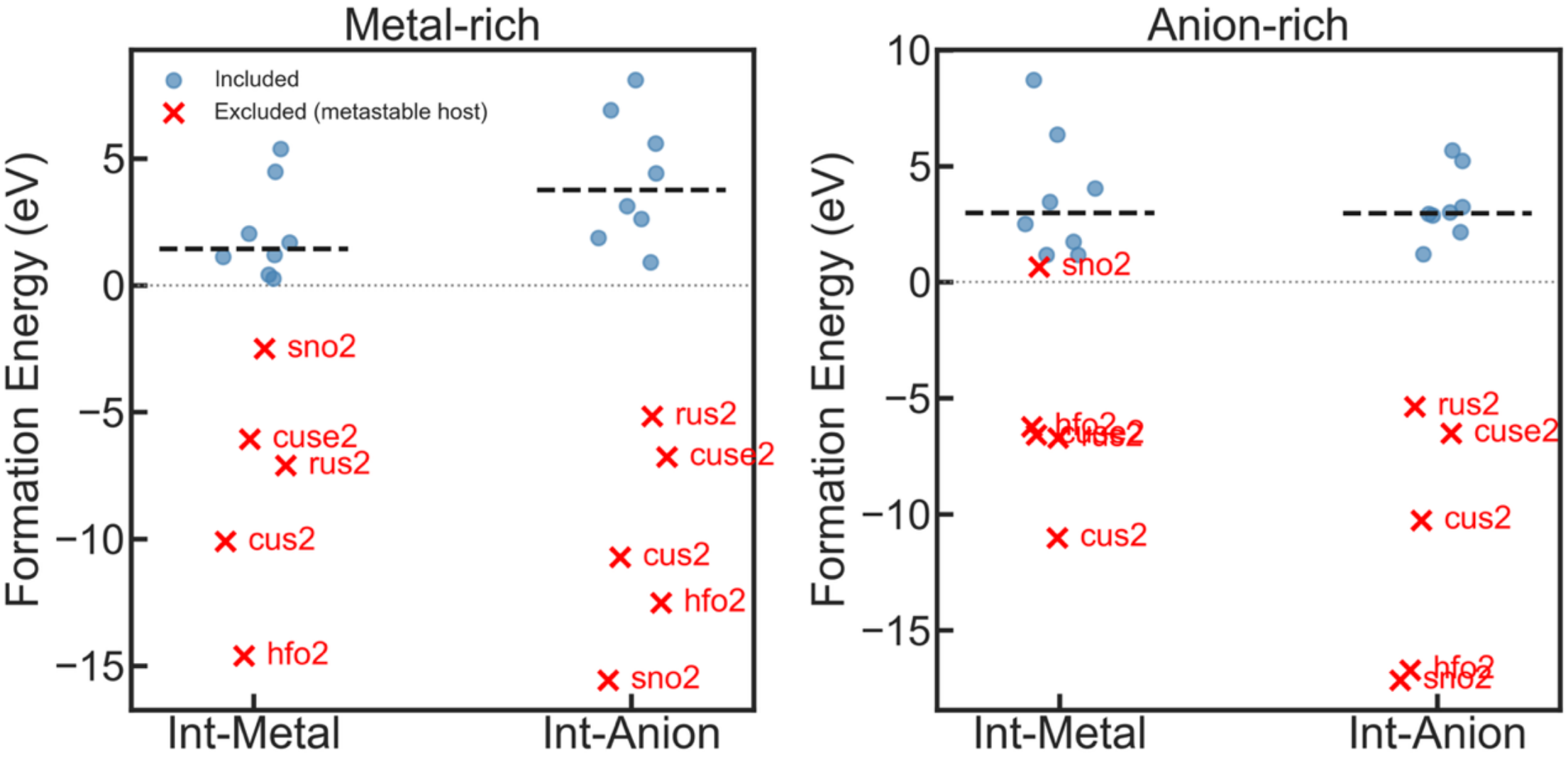

**Figure S6**. Formation energies of interstitial anions (a) and cations (b).

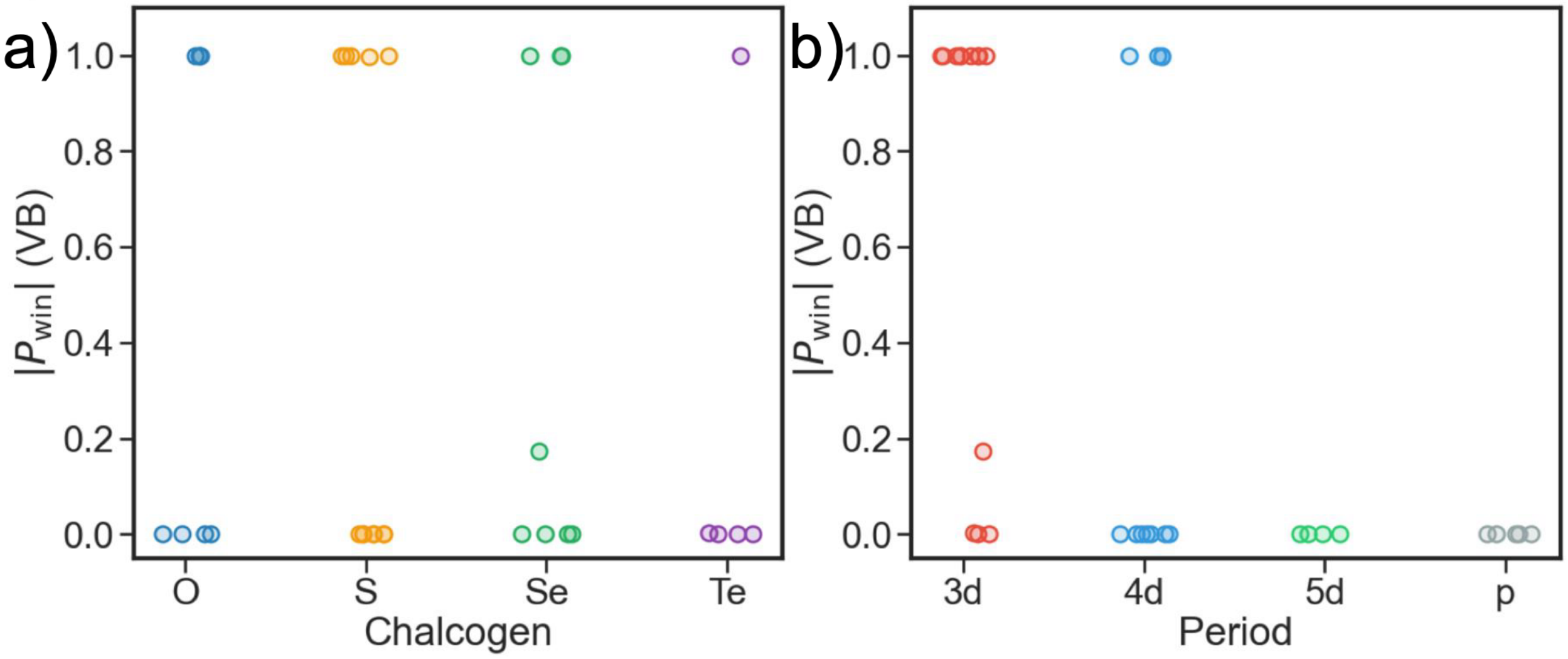

**Figure S7**. Polarization across species: a) anions b) and cation period.

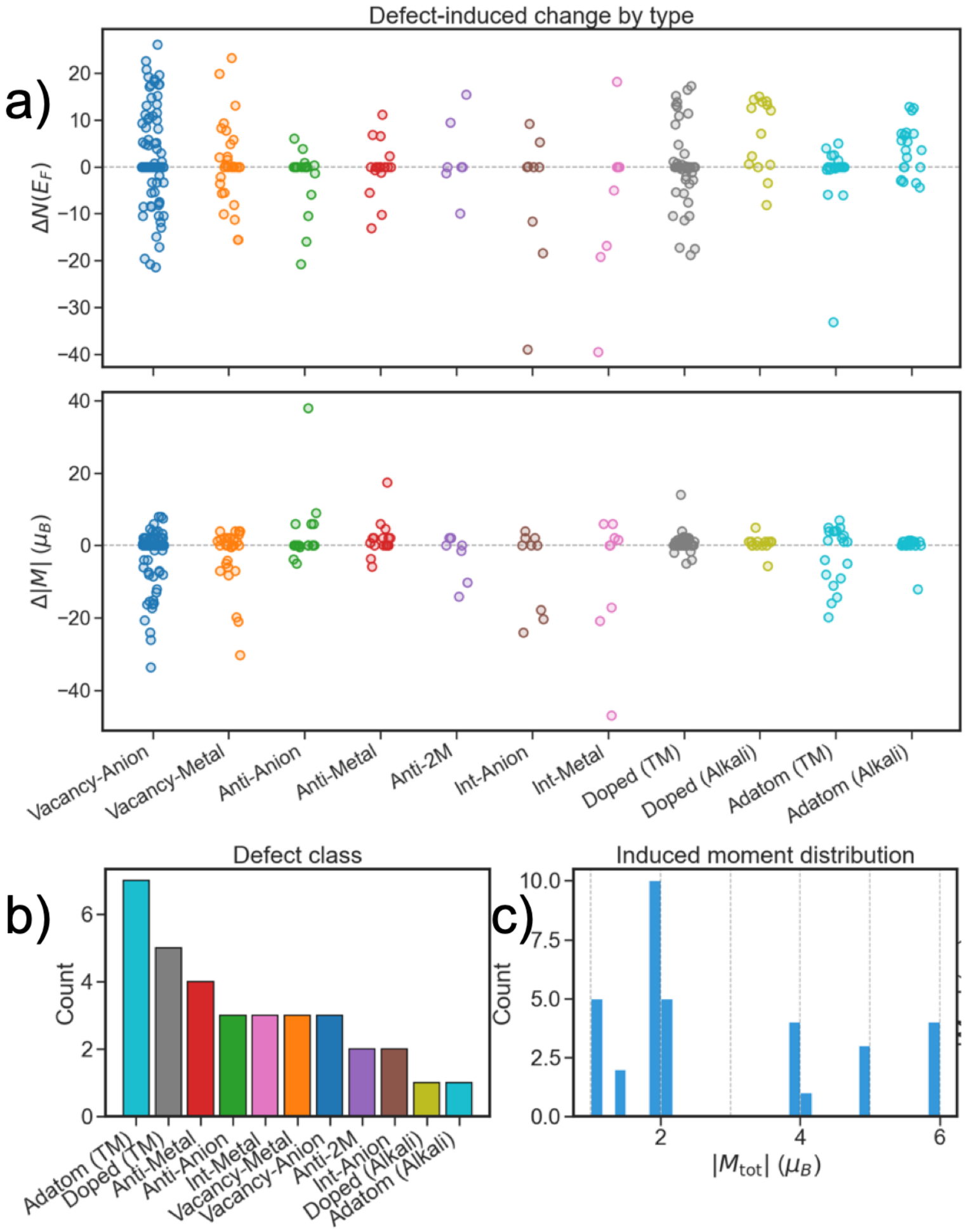

**Figure S8.** Defect-induced electronic and magnetic changes: (a) change in Fermi-level DOS and magnetic moment by defect type, (b) number of moment-inducing defects in nonmagnetic semiconducting hosts by defect type, and (c) distribution of induced moments.

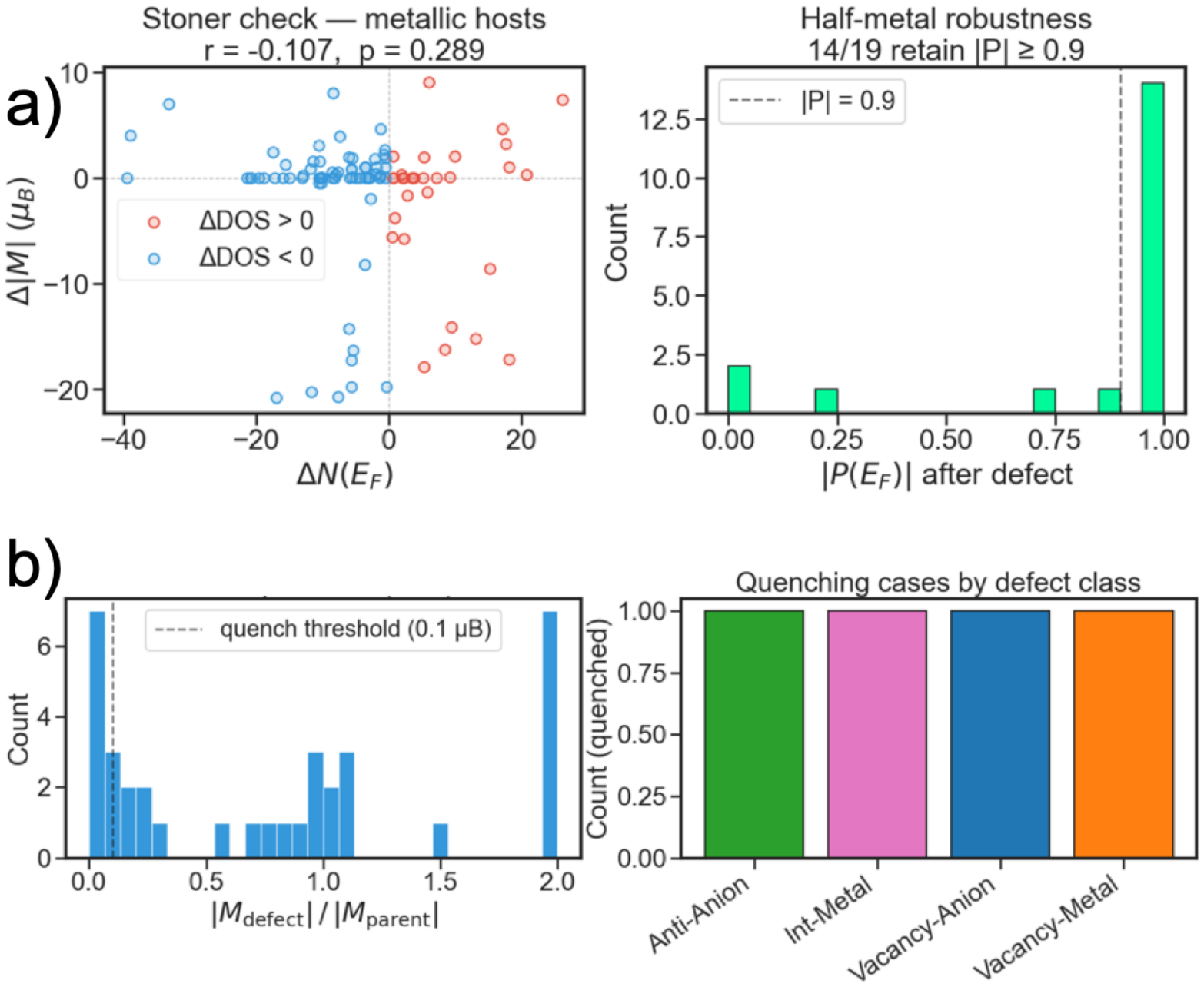

**Figure S9.** Defect effects in metallic and half-metallic hosts. (a) Left: change in magnetic moment and Fermi-level for metallic hosts. Right: Fermi-level spin polarization of half-metals after defect introduction. (b) Left: ratio of defective to pristine moment. Right: moment-quenching cases by defect class.

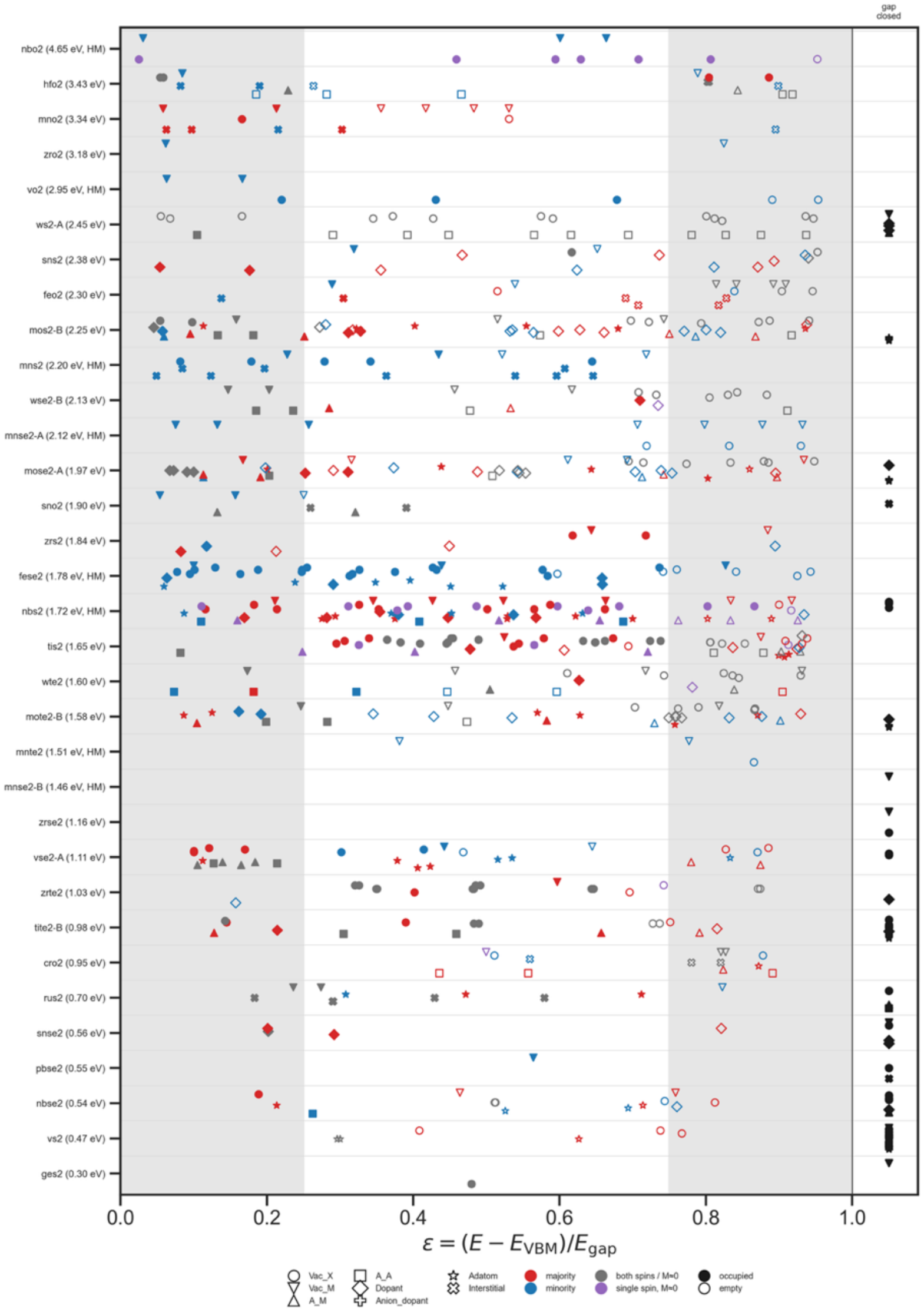

**Figure S10.** HSE06 defect-induced intra-gap levels for semiconducting hosts and the gapped spin channel of half-metallic hosts, sorted by band gap ($\varepsilon$) after alignment on the anion semicore s band far from the defect; shaded regions mark shallow levels ($\varepsilon < 0.25$, $\varepsilon > 0.75$). Marker shape denotes defect class, color the spin channel, and fill the occupation; gap-closing defects are marked at the righ.

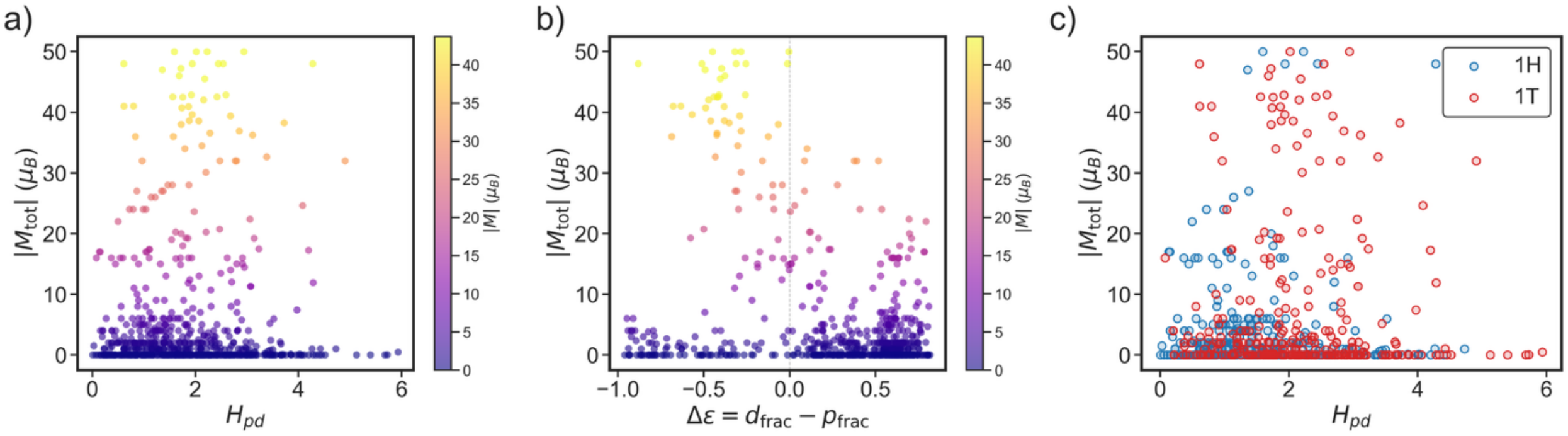

**Figure S11.** Relating magnetic moments to orbital descriptors: (a) total moment versus the p-d hybridization index, (b) total moment versus the d-p weight difference ($\Delta\varepsilon$), (c) total moment versus p-d hybridization by host phase (1H or 1T).

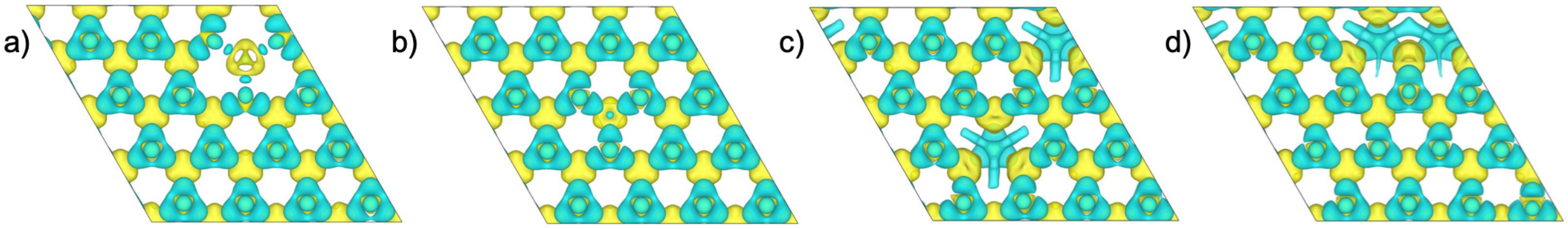

**Figure S12.** Charge density difference examples with $WSe_2$: a) $A_A$ defects, b) Re-Dopants, c) Dispersed $V_A$, d) Paired $V_A$.

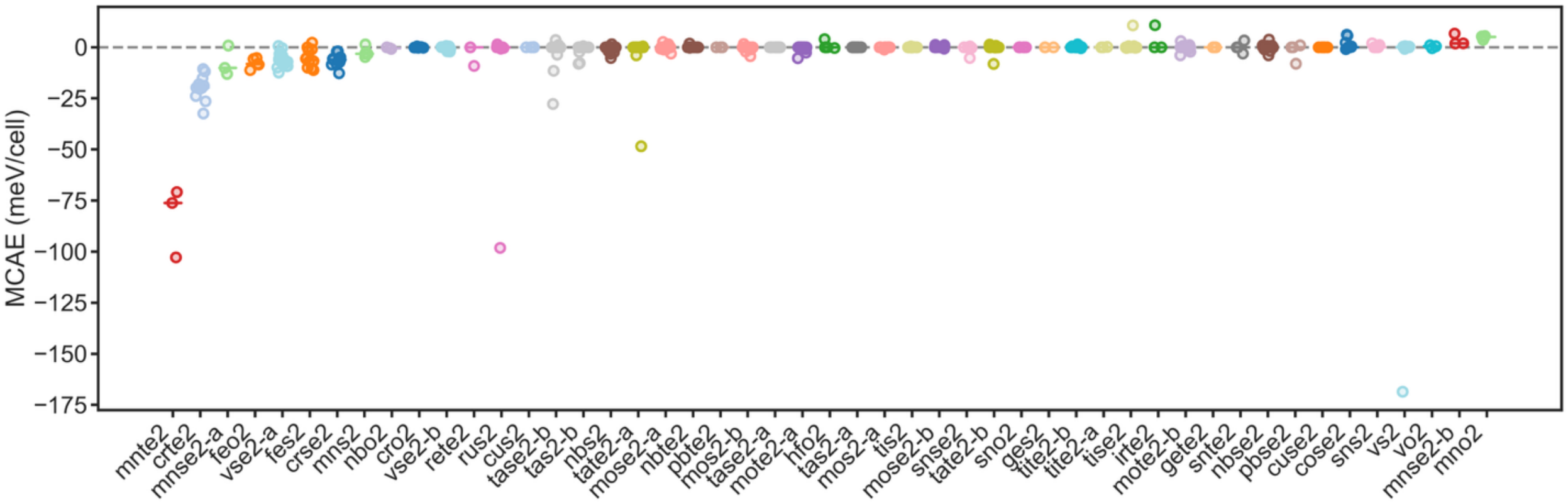

**Figure S13.** Distribution of MCAE per parent structure.

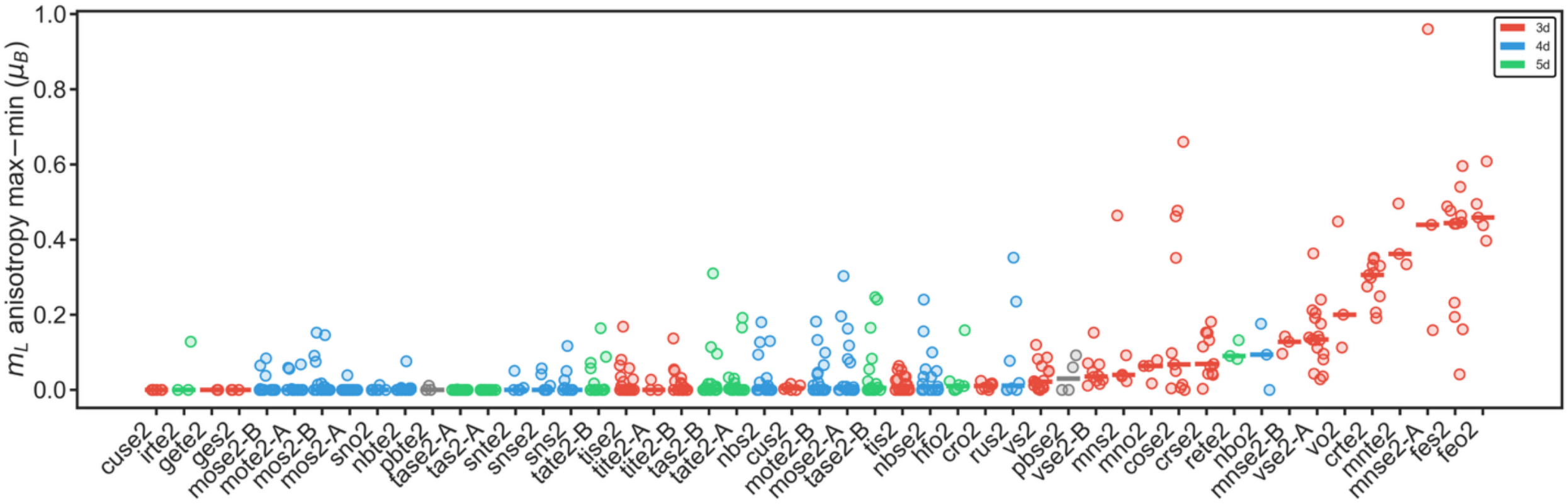

**Figure S14.** Distribution of host material’s orbital moment changes with magnetization direction. Hosts ordered left to right with increasing anisotropy.

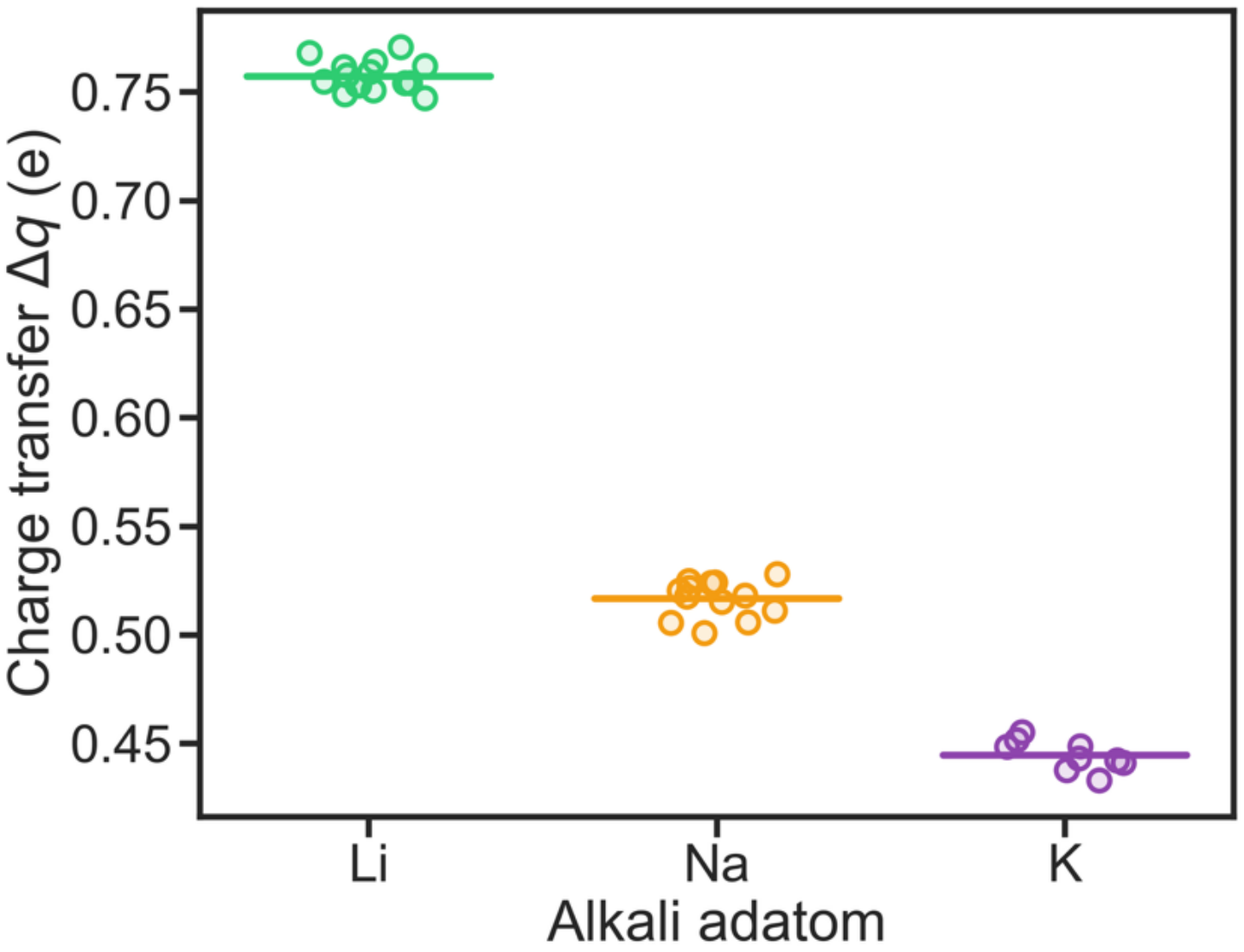

**Figure S15.** Distribution alkali adatom $\Delta q$ with the dashed lines indicating the mean value.

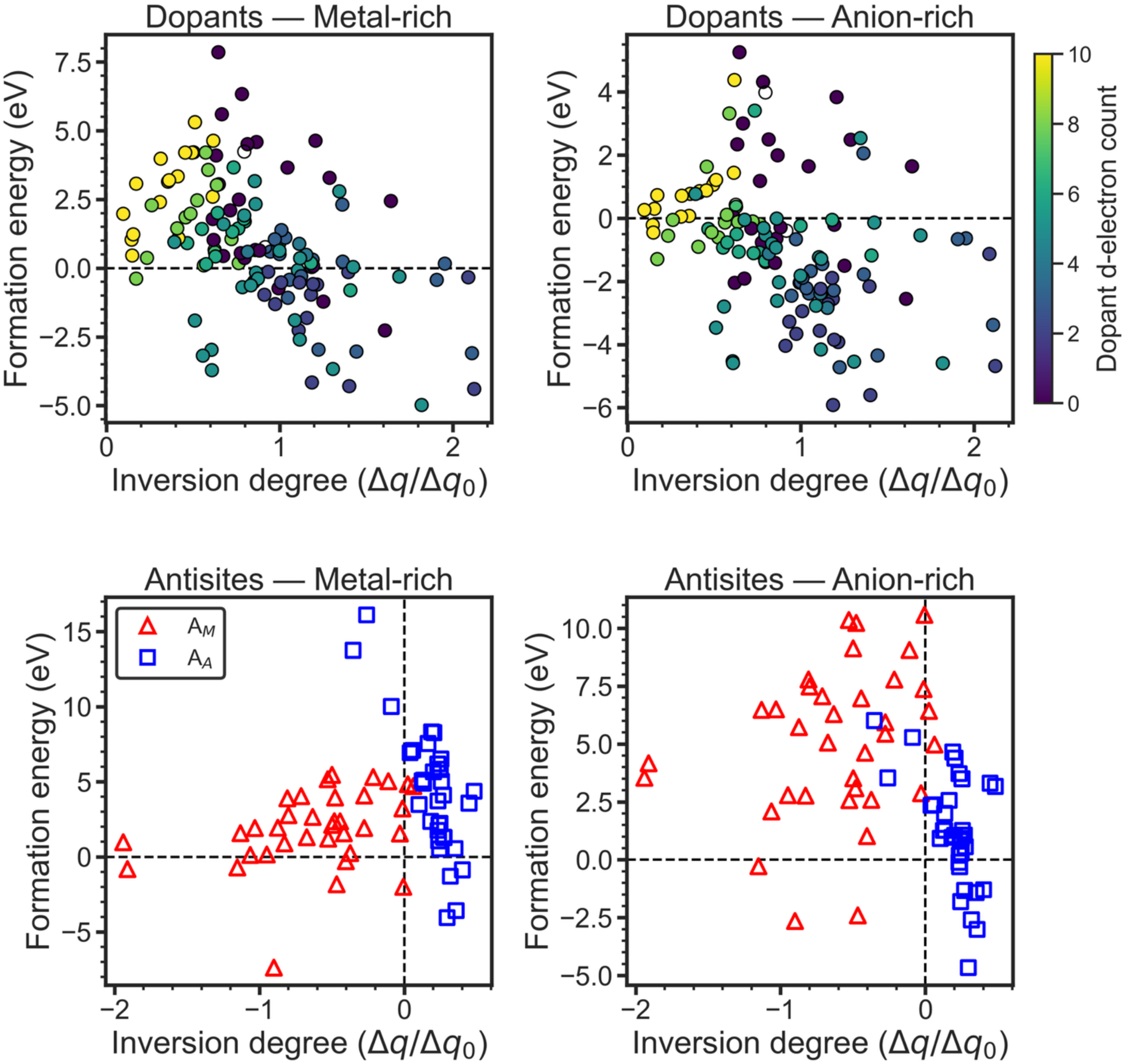

**Figure S16.** Inversion degree versus formation energy. Top: cation-site substitutional dopants under metal-rich (left) and anion-rich (right) conditions, colored by dopant d-electron count. Bottom: metal-on-anion ($A_M$, red triangles) and anion-on-metal ($A_A$, blue squares) antisites under the same two limits. Dashed lines mark zero formation energy and zero inversion degree.